\documentclass[10pt,journal,twoside,web]{ieeecolor}

\usepackage{etoolbox}
\makeatletter
\@ifundefined{color@begingroup}%
  {\let\color@begingroup\relax
   \let\color@endgroup\relax}{}%
\def\fix@ieeecolor@hbox#1{%
  \hbox{\color@begingroup#1\color@endgroup}}
\patchcmd\@makecaption{\hbox}{\fix@ieeecolor@hbox}{}{\FAILED}
\patchcmd\@makecaption{\hbox}{\fix@ieeecolor@hbox}{}{\FAILED}

\usepackage{T_IEEEjournal}

\usepackage{amsmath,amssymb}
\usepackage{bm}
\usepackage{mathtools}

\newtheorem{theorem}{Theorem}
\newtheorem{assum}{Assumption}

\newtheorem{rem}{Remark}

\usepackage{graphicx}

\usepackage{tabularx}

\usepackage[hang,small,bf]{caption}
\usepackage[subrefformat=parens]{subcaption}
\usepackage[hyphens]{url}

\usepackage{comment}
\usepackage{cite}

\usepackage{algorithm} %added
\usepackage{algpseudocode} %added

\allowdisplaybreaks

\renewcommand{\QED}{\QEDopen}

\usepackage[dvipsnames]{xcolor}
\usepackage{booktabs,multirow}

\newcommand{\hs}{\hspace{-2mm}}
\newcommand{\R}{\mathbb{R}}
\newcommand{\Z}{\mathbb{Z}}
\newcommand{\mcal}[1]{\mathcal{#1}}
\newcommand{\Exp}{\mathbb{E}}

\newcommand{\ul}[1]{\underline{#1}}
\newcommand{\iTheta}{\mathit{\Theta}}
\newcommand{\tr}[1]{{\rm Tr}\left(#1\right)}
\newcommand{\rmx}{{\rm x}}
\newcommand{\rmy}{{\rm y}}
\newcommand{\rmw}{{\rm w}}
\newcommand{\rmv}{{\rm v}}
\newcommand{\rmA}{{\rm A}}
\newcommand{\rmC}{{\rm C}}
\newcommand{\rmQ}{{\rm Q}}
\newcommand{\rmR}{{\rm R}}
\newcommand{\rmP}{{\rm P}}
\newcommand{\rmX}{{\rm X}}
\newcommand{\Ph}{P_{\rm h}}
\newcommand{\pt}{p_{\rm h}}
\newcommand{\Pc}{P_{\rm c}}
\newcommand{\pc}{p_{\rm c}}
\newcommand{\Pfh}{\Ph^{\rm f}}
\newcommand{\Bf}{B^{\rm f}}
\newcommand{\Kf}{K^{\rm f}}
\newcommand{\Tf}{T^{\rm f}}
\newcommand{\sigmaf}{\sigma^{\rm f}}

\DeclareMathOperator*{\argmin}{arg\,min}

\newtheorem{lem}{Lemma}
\newtheorem{defin}{Definition}
\newtheorem{prop}{Proposition}

\newenvironment{taligned}
  {\let\displaystyle\textstyle\begin{aligned}}
  {\end{aligned}}

\begin{document}
\title{Monotonicity in Sensor Scheduling for Remote State Estimation over Hidden Markov Channels}

\author{Koei~Mitsuhashi and Hampei~Sasahara,~\IEEEmembership{Member, IEEE}% <-this % stops a space
\thanks{K. Mitsuhashi is with the Department of Systems and Control Engineering, School of Engineering, Institute of Science Tokyo, Tokyo, 152-8552 Japan;
e-mail: mitsuhashi.k.b519@m.isct.ac.jp.} 
\thanks{H. Sasahara is with the Department of Information Physics and Computing, Graduate School of Information Science and Technology, the University of Tokyo, Tokyo, 113-8656 Japan; e-mail: hsasahara@g.ecc.u-tokyo.ac.jp.} 
\thanks{This work was supported in part by JSPS KAKENHI Grant Number JP24K17296 and JST PRESTO Grant Number JPMJPR26K3.}
\thanks{Manuscript received Xxx xx, 20xx; revised Xxx xx, 20xx.}
}

%\markboth{IEEE Transactions on Control of Network Systems,~Vol.~XX, No.~XX, December~2026}%
\markboth{IEEE Transactions,~Vol.~XX, No.~XX, December~2026}%
{Mitsuhashi \MakeLowercase{\textit{et al.}}: Monotonicity in Sensor Scheduling for Remote State Estimation over Hidden Markov Channels}

\maketitle

\begin{abstract}
This paper considers sensor scheduling for remote state estimation over an unreliable channel with a hidden Markovian mode.
A scheduler selects actions based on the time elapsed since the last successful transmission (holding time), observed through acknowledgment feedback from a remote estimator, to balance estimation performance and action cost.
While structural monotonicity has been established in various settings with observable channel modes, standard monotonicity arguments fail under partial observability because the holding-time transition kernel violates total positivity of order two.
In this paper, we restore the order-preserving property of the transition kernel by introducing a novel technique called state-space folding.
This enables us to prove that the value function is increasing in the holding time and in the belief with respect to the monotone likelihood ratio (MLR) order.
Furthermore, in an optimal stopping formulation, we prove that the stopping region is an MLR upper set that expands with the holding time.
Leveraging this structure, we develop a computationally efficient policy design algorithm that optimizes a low-dimensional family of structured policies via simultaneous perturbation stochastic approximation.
Numerical examples demonstrate near-optimal performance with nearly constant training time as the number of channel modes increases and greater robustness to hyperparameters than unstructured policies.
\end{abstract}


\section{Introduction}
%\IEEEPARstart{N}{etworked} control systems; remote state estimation; security context; transmission scheduling; its necessity, role, and difficulty;

%structural approach; concise review on structural monotonicoty; its intuition and advantages; extensions;

%challenge: partially observable setting; structural approach for POMDP; failures of previous attempts;

%our finding; key idea; theoretical implications;

%our proposed algorithm; numerical results;

%our contibutions; i) proving applicability of structural approaches to partially observable settings; ii) developing novel technique (state-space folding) for analysis; iii) proposing novel algorithm leveraging monotonicity; iv) veryfing its effectiveness numerically;

\IEEEPARstart{N}{etworked} control systems are now pervasive, rendering remote state estimation over unreliable communication channels a fundamental task~\cite{sinopoli2004kalman,shi2010kalman}.
Since packet losses and communication delays degrade estimation performance, sensor scheduling, including channel selection, transmission decisions, and power allocation, plays a crucial role~\cite{wu2012event}.
Channel degradation arises from causes ranging from natural ones, such as equipment aging, to adversarial ones, such as denial-of-service (DoS) attacks, and has thus drawn attention from the security perspective~\cite{zhang2015optimal,li2017sinr,ishii2022security,sasahara2023asymptotic}.
A scheduler that intervenes too early incurs unnecessary costs, whereas one that intervenes too late suffers from deteriorating estimation performance.

An important line of research on sensor scheduling concerns the structural properties of value functions and optimal scheduling policies in the underlying Markov decision processes (MDPs).
In particular, the optimality of threshold policies has been established under independent and identically distributed packet losses~\cite{leong2015optimality}.
The underlying intuition is that estimation performance deteriorates as the holding time, i.e., the time elapsed since the last successful transmission, increases.
Related structural results have been obtained for time-varying channels~\cite{qi2017optimal,wei2023double}, multiple sensors~\cite{wu2018optimal}, uncertain channel statistics~\cite{wu2020learning}, and channel degradation due to wear~\cite{luo2026remote}.
Exploiting structural monotonicity narrows the policy search space and can substantially reduce the computational cost of both policy design and implementation~\cite{roy2021online,nakhleh2022deeptop}.

However, existing analyses typically assume that the channel mode is fully observable, which is often unrealistic in practice.
%Although extensions to hidden channel modes have been explored, structural monotonicity has not been established for the resulting partially observable Markov decision processes (POMDPs).
In such cases, the scheduler must infer the channel mode from available information, such as acknowledgment feedback from the remote estimator, leading to a partially observable Markov decision process (POMDP).
A common approach to monotonicity analysis under partial observability relies on total positivity of order two (TP2) properties of the underlying transition kernels~\cite{krishnamurthy2025partially}.
However, existing works~\cite{liu2022rollout,sun2025optimal} have pointed out that this approach fails because the holding-time transition kernel violates TP2, posing a fundamental obstacle to extending monotonicity results.
Furthermore, modeling gradual channel degradation or multi-stage threats may require more than two channel modes.
In such cases, the monotone likelihood ratio (MLR) order on the belief simplex is only a partial order, complicating the characterization of threshold policies.
Alternative approaches have been proposed, including rollout-based approximations~\cite{liu2022rollout}
and two-stage approaches that explicitly estimate the channel mode prior to scheduling~\cite{sun2024optimal}.
While the former relies on an approximation of the cost-to-go and the latter requires a separate channel-mode estimation step, establishing monotonicity directly for the underlying POMDP would provide a theoretical basis for efficient policy design.

This study establishes structural monotonicity under partial observability by introducing a novel technique, referred to as \emph{state-space folding}.
The key insight is that the violation of TP2 stems from the dependence of the support of the holding-time transition kernel on the current holding time.
%, even though the probabilities of transmission success and failure are independent of it for a given channel mode and action.
State-space folding exploits this observation by representing the possible transitions on a common binary space corresponding to transmission success and failure.
This transformation restores TP2 properties and enables monotonicity analysis under partial observability. In particular, we prove that the value function increases with the holding time and as the belief shifts toward less favorable channel modes in the MLR order, consistent with the results under full observation.

We further investigate the implications of this monotonicity for optimal scheduling policies.
To this end, we consider an optimal stopping formulation, in which the monotonicity of the continuation cost directly determines the structure of the optimal policy~\cite[Chap.~13]{krishnamurthy2025partially}.
We show that the optimal stopping region forms an MLR upper set on the belief simplex and expands with the holding time.
This result generalizes the scalar threshold in the binary case~\cite{sasahara2026structural} to a switching curve for each holding time.
To exploit this structure, we construct a low-dimensional policy class by approximating the switching curves with parallel hyperplanes whose offsets vary monotonically with the holding time.
We then optimize the policy parameters offline via simultaneous perturbation stochastic approximation (SPSA).
Numerical examples demonstrate that the proposed method achieves near-optimal performance with nearly constant training time as the number of channel modes increases.
The proposed policy class also exhibits greater robustness to the choice of a hyperparameter during training than unstructured policies.

The contributions of this paper are as follows:
i) establishing the monotonicity of the value function with respect to the holding time and the MLR order on
beliefs via state-space folding;
ii) characterizing the threshold structure of the optimal stopping policy and the nested structure of the stopping regions;
iii) developing a computationally efficient SPSA-based algorithm for policy design that exploits these structural properties;
iv) numerically evaluating the optimality gap, computational efficiency, and robustness of the proposed method.

A preliminary version of this work appeared in~\cite{sasahara2026structural}, which considers
only binary channel modes.
The present paper extends the analysis to an arbitrary finite number of channel modes, addressing the additional difficulty arising from the partial nature of the MLR order on beliefs.
Furthermore, this paper develops and numerically evaluates a policy design algorithm that exploits the established structural properties.

\if0
\subsection*{Related Work}

(remote state estimation/scheduling);

(monotonicity analysis and its applications);
\fi

\subsection*{Organization and Notation}

This paper is organized as follows.
Section~\ref{sec:prob} formulates the problem.
Section~\ref{sec:mono} establishes the monotonicity of the value function and Section~\ref{sec:alg} analyzes the optimal stopping policy structure and develops a design algorithm.
Section~\ref{sec:sim} presents numerical examples, and Section~\ref{sec:conc} concludes the paper.

%\emph{Notation:}
We denote
the sets of real numbers, integers, and nonnegative integers by $\R,\Z,\Z_+,$ respectively,
the $n$-dimensional Euclidean space by $\R^n,$
the trace of a matrix $M$ by $\tr{M},$
the spectral radius of a matrix $M$ by $\rho(M)$,
the maximum singular value of a matrix $M$ by $\|M\|_2$,
and
the positive and negative definiteness of a symmetric matrix $M$ by $M\succ0$ and $M\prec 0$, respectively.
Throughout this paper, the terms ``increasing'' and ``decreasing'' are used in the weak sense to mean non-decreasing and non-increasing.
A nonnegative function $f(x,y)$ is said to be TP2 if
\[
f(x_1,y_1)f(x_2,y_2) - f(x_1,y_2)f(x_2,y_1) \geq 0
\]
for any $x_1<x_2$ and $y_1<y_2$.
For two probability mass functions $p_1$ and $p_2$, we write $p_1\leq_r p_2$ if $f(i,x):=p_i(x)$ is TP2 in $(i,x)$.
This order is called the MLR order.
A function $v$ is said to be MLR increasing if $p_1\leq_r p_2$ implies $v(p_1)\leq v(p_2)$.
These notions are standard in stochastic order theory, and their relevant properties are reviewed in Appendix~\ref{app:SOT}.

\section{Problem Formulation}
\label{sec:prob}

\subsection{Remote State Estimation, Sensor Scheduling, Hidden Markov Channel}

Following the standard setting in remote state estimation~\cite{sinopoli2004kalman,shi2010kalman}, we consider the discrete-time linear time-invariant system
%$\rmx_{t+1} = \rmA\rmx_t + \rmw_t$ and $\rmy_t = \rmC\rmx_t + \rmv_t,$
\[
\left\{
\begin{array}{ll}
 \rmx_{t+1} \hs & = \rmA\rmx_t + \rmw_t,\\
 \rmy_t \hs & = \rmC\rmx_t + \rmv_t,
\end{array}
\right.
\]
where $\rmx_t\in\mathbb{R}^n$ is the system state, $\rmy_t\in\mathbb{R}^m$ is the measured output, and $\rmw_t$ and $\rmv_t$ are  independent and identically distributed (i.i.d.) Gaussian random noises with zero mean and covariance matrices $\rmQ\succeq0$ and $\rmR\succ 0,$ respectively.
As in standard Kalman filtering, we assume that the pair $(\rmA,\rmC)$ is observable and $(\rmA,\sqrt{\rmQ})$ is controllable.

\begin{figure}[t]
  \centering
  \includegraphics[width=0.98\linewidth]{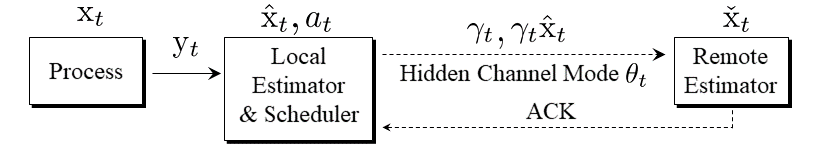}
  \caption{
  Overall system architecture.
  }
  \label{fig:sys_architecture}
\end{figure}

The overall system architecture considered in this study is illustrated by Fig.~\ref{fig:sys_architecture}.
First, the local estimator, often referred to as a smart sensor~\cite{li2017sinr}, estimates the state $\rmx_t$ at each time step according to the minimum mean-squared error (MMSE) criterion:
%$\hat{\rmx}_t \coloneqq \Exp\left[ \rmx_t|\rmy_0,\ldots,\rmy_t \right],$
\[
 \hat{\rmx}_t \coloneqq \Exp\left[ \rmx_t|\rmy_0,\ldots,\rmy_t \right],
\]
which can be computed using the standard Kalman filter~\cite{anderson2005optimal}.
The corresponding error covariance matrix
%$\hat{\rmP}_t\coloneqq \Exp\left[ (\rmx_t-\hat{\rmx}_t)(\rmx_t-\hat{\rmx}_t)^{\sf T}| \rmy_0,\ldots,\rmy_t \right]$
\[
 \hat{\rmP}_t\coloneqq \Exp\left[ (\rmx_t-\hat{\rmx}_t)(\rmx_t-\hat{\rmx}_t)^{\sf T}| \rmy_0,\ldots,\rmy_t \right]
\]
%and the prior error covariance $\hat{P}_{t+1|t}\coloneqq A\hat{P}_tA^{\sf T}+Q$ satisfy the relatinoship~\cite{shi2010kalman}
satisfies the recursion
$\hat{\rmP}_{t+1} = \tilde{g}\circ h(\hat{\rmP}_t)$
%\[
 %%\hat{P}_{t+1|t} = h(\hat{P}_t),\quad \hat{P}_{t+1} = \tilde{g}\circ h(\hat{P}_t)
 %\hat{\rmP}_{t+1} = \tilde{g}\circ h(\hat{\rmP}_t)
%\]
where
%$h(\rmX)\coloneqq \rmA\rmX\rmA^{\sf T}+\rmQ,$
%$\tilde{g}(\rmX) \coloneqq \rmX-\rmX\rmC^{\sf T}(\rmC\rmX\rmC^{\sf T}+\rmR)^{-1}\rmC\rmX$~\cite{shi2010kalman}.
\[
\begin{array}{l}
 h(\rmX)\coloneqq \rmA\rmX\rmA^{\sf T}+\rmQ,\\
 \tilde{g}(\rmX) \coloneqq \rmX-\rmX\rmC^{\sf T}(\rmC\rmX\rmC^{\sf T}+\rmR)^{-1}\rmC\rmX.
\end{array}
\]
Under the controllability and observability assumptions, the local estimation error covariance $\hat{\rmP}_t$ converges exponentially to a steady-state value $\bar{\rmP}$ regardless of the initial covariance~\cite{anderson2005optimal}.
The steady-state covariance satisfies $\tilde{g}\circ h(\bar{\rmP})=\bar{\rmP}$.
%We make the following assumption, which is standard in the literature on sensor scheduling for remote state estimation~\cite{leong2015optimality,qi2017optimal}.
%\begin{assum}
%    The local Kalman filter operates in steady state, i.e., $\hat{\rmP}_t=\bar{\rmP}$ for all $t\in\mathbb{Z}_+$.
%\end{assum}
Throughout this paper, we assume that the local Kalman filter operates in steady state, i.e., $\hat{\rmP}_t=\bar{\rmP}$ for all $t\in\mathbb{Z}_+$.
This assumption is standard in the literature on sensor scheduling for remote state estimation~\cite{leong2015optimality,qi2017optimal}.
It is a reasonable approximation when the local Kalman filter has been operating for a sufficiently long time before scheduling begins.

The local estimator transmits the estimated state $\hat{\rmx}_t$ to the remote estimator over an unreliable communication channel.
Let $\gamma_t=1$ and $\gamma_t=0$ indicate successful and failed transmissions at time $t$, respectively.
Denote by $\check{\rmx}_t$ the MMSE estimate of $\rmx_t$ at the remote estimator:
%$\check{\rmx}_t \coloneqq \Exp\left[ \rmx_t|\gamma_0,\ldots,\gamma_t,\gamma_0\hat{\rmx}_0,\ldots,\gamma_t\hat{\rmx}_t \right].$
\[
 \check{\rmx}_t \coloneqq \Exp\left[ \rmx_t|\gamma_0,\ldots,\gamma_t,\gamma_0\hat{\rmx}_0,\ldots,\gamma_t\hat{\rmx}_t \right].
\]
This remotely estimated state and the corresponding error covariance matrix, defined by
%$\rmP_t\coloneqq\Exp[(\check{\rmx}_t-\rmx_t)(\check{\rmx}_t-\rmx_t)^{\sf T}|\gamma_0,\ldots,\gamma_t,\gamma_0\hat{\rmx}_0,\ldots,\gamma_t\hat{\rmx}_t],$
\[
 \rmP_t\coloneqq\Exp[(\check{\rmx}_t-x_t)(\check{\rmx}_t-x_t)^{\sf T}|\gamma_0,\ldots,\gamma_t,\gamma_0\hat{\rmx}_0,\ldots,\gamma_t\hat{\rmx}_t]
\]
evolve recursively according to
\[
 (\check{\rmx}_{t+1},\rmP_{t+1}) = \left\{
 \begin{array}{ll}
  (\hat{\rmx}_{t+1},\bar{\rmP}), & {\rm if}\ \gamma_{t+1}=1,\\
  (\rmA\check{\rmx}_t,h(\rmP_t)), & {\rm otherwise}.
 \end{array}
 \right.\\
\]
The estimation performance is evaluated using the trace of the error covariance matrix, which depends solely on the holding time $\tau_t\in\mcal{T}\coloneqq\Z_+$, defined as the number of time steps since the most recent successful transmission.
The holding time evolves as
%$\tau_{t+1}=0$ if $\gamma_{t+1}=1$ and $\tau_{t+1}=\tau_t+1$ otherwise.
\[
 \tau_{t+1}=\left\{
 \begin{array}{ll}
 0, & {\rm if}\ \gamma_{t+1}=1,\\
 \tau_t+1 & {\rm otherwise}.
 \end{array}
 \right.
\]
Consequently, the estimation error at time $t$ can be expressed as
\[
 c_{\rm s}(\tau_t)\coloneqq\tr{\rmP_t}=\tr{h^{\tau_t}(\bar{\rmP})},
\]
where $h^\tau$ denotes the $\tau$-fold composition of $h$.
An important property is its monotonic dependence on the holding time~\cite[Lemma 4.1]{leong2015optimality}.
\begin{prop}\label{prop:monotonicity_cost}
    The estimation error $c_{\rm s}(\tau)$ is increasing with respect to the holding time $\tau\in\mcal{T}$.
\end{prop}
This property will be leveraged in our subsequent analysis of the monotonic structure.

At every time step, the scheduler implemented with the local estimator observes the holding time $\tau_t$ through an acknowledgment (ACK) signal sent by the remote estimator indicating whether the most recent transmission was successful.
Based on the received ACK, the local estimator updates its information regarding the transmission outcome and the holding time.
%, which in turn informs the selection of the subsequent scheduling action.
We assume that the ACK link is reliable, which is standard in the remote estimation and scheduling literature~\cite{leong2015optimality,qi2017optimal}.

%reflecting the fact that the remote estimator is usually more powerful than the local sensor and that ACK packets carry only a very small amount of information, thereby requiring minimal communication capacity.
%Note that this assumption is standard in the remote estimation and scheduling literature~\cite{leong2015optimality,qi2017optimal}.

The scheduler selects a sensor scheduling action $a_t\in\mcal{A}$, incurring an associated cost $c_{\rm a}(a_t)\in\mathbb{R}$, based only on the observed trajectory of the holding time $\tau_t$.
% Remark: The scheduler can use other information such as x_t but we assume it for mathematical tractability.
This action influences the probability of successful transmission and the evolution of the channel mode, as described below.
Typical examples of such actions include switching to another communication channel~\cite{ding2017multi,xu2023optimal}, deciding whether to transmit a packet in a given time slot~\cite{leong2015optimality}, and adjusting the transmission power to improve communication quality~\cite{liu2022rollout}.
For simplicity, we assume the action set to be finite.

The communication channel has a hidden mode $\theta_t \in \iTheta \coloneqq \{0,1,\ldots,M\}$ with $M \geq 1$. 
This mode cannot be directly observed by the scheduler and transitions according to the transition probability $\Pc(\theta_{t+1} | \theta_t , a_t)$.
The mode represents the degree of channel degradation, where $\theta = 0$ and $\theta = M$ correspond to the most and the least favorable channel conditions, respectively.
Let $\lambda(\theta, a) \in (0,1)$ denote the probability of successful transmission under the mode $\theta$ and the action $a$.
Consistently with this interpretation, we assume that
\begin{equation}\label{eq:lambda_monotone}
 \lambda(\theta_1, a) \geq \lambda(\theta_2, a)
 \end{equation}
for any $a \in \mcal{A}$ and $\theta_1 \leq \theta_2$.
In the binary case $M = 1$, the model reduces to the setting in ~\cite{sasahara2026structural}, which includes the Gilbert--Elliott (GE) channel~\cite{mushkin1989capacity} and persistent failure models with a geometrically distributed change time.
On the other hand, the non-binary mode set enables us to describe, for example, gradual degradation of communication equipment and adversarial interference with multiple intensity levels~\cite{li2017sinr}.
%For instance, a jamming or denial-of-service (DoS) attack reduces the successful transmission probability to an extent that depends on the attack intensity~\cite{li2017sinr}.
Note that finite-state Markov channels with more than two states have been considered in the fully observable setting~\cite{wei2023double}.

We make the following assumption.
\begin{assum}\label{assum:mode_TP2}
    The channel mode transition kernel $\Pc(\theta'|\theta,a)$ is TP2 in $(\theta,\theta')$ for any $a\in\mcal{A}$.
\end{assum}

Assumption~\ref{assum:mode_TP2} requires that, for any $\theta_1 < \theta_2$, $\Pc(\cdot|\theta_1,a) \leq_{\rm r} \Pc(\cdot | \theta_2, a)$; that is, the worse the current mode is, the more likely the next mode is to be worse in the sense of the MLR order. This assumption is satisfied by many commonly used channel models.
For $M = 1$, the TP2 property is equivalent to $\Pc(0|0,a) \geq \Pc(0|1,a)$. 
This condition holds for GE channels where the self-transition probabilities are dominant and for persistent failure models where $\Pc(0|1,a) = 0$.
For general $M$, consider channels whose mode changes by at most one level per time step, i.e., $\Pc(\theta'|\theta,a)=0$ whenever $|\theta'-\theta|\geq2$.
Under this structure, one can easily verify that cross-differences can be negative only in adjacent $2 \times 2$ minors, and hence the kernel is TP2 if and only if 
\[
\Pc(\theta | \theta, a)\Pc(\theta+1 | \theta + 1, a) \geq \Pc(\theta + 1 | \theta, a)\Pc(\theta | \theta + 1, a)
\]
for any $\theta \in \{0, \ldots, M - 1\}$.
This condition holds, for instance, when $\Pc(\theta|\theta,a)\geq1/2$ for any $\theta\in\iTheta$.
In particular, a degradation chain in which the mode deteriorates by one level with a certain probability and otherwise remains unchanged, with the worst mode $M$ being absorbing, satisfies Assumption~\ref{assum:mode_TP2}.
%since $\Pc(\theta | \theta + 1, a) = 0$.

\subsection{POMDP Formulation}

We formulate the sensor scheduling problem as a POMDP.
The system state is given by the pair $(\tau_t,\theta_t)$.
Accordingly, the state space is defined as $\mcal{X}\coloneqq \mcal{T}\times\iTheta$, the action space as $\mcal{A}$, and the observation space as $\mcal{Y}\coloneqq\mcal{T}$.
At each time step, the channel mode evolves according to its Markov process, followed by a transmission attempt.
The state transition kernel factorizes as
%$P(\tau',\theta'|\tau,\theta,a) = \Ph(\tau'|\tau,\theta',a)\Pc(\theta'|\theta,a),$
\[
 P(\tau',\theta'|\tau,\theta,a) = \Ph(\tau'|\tau,\theta',a)\Pc(\theta'|\theta,a),
\]
where the holding-time transition kernel $\Ph$ is given by
\[
\Ph(\tau'|\tau,\theta',a) \coloneqq
 \left\{
 \begin{array}{ll}
  \lambda(\theta',a), & {\rm if}\ \tau'=0,\\
  1-\lambda(\theta',a), & {\rm if}\ \tau'=\tau+1,\\
  0, & {\rm otherwise}.
 \end{array}
 \right.
\]
The initial distributions are given by $\tau_0\sim \pt$ and $\theta_0\sim \pc$, respectively.
Since the holding time is perfectly observed through ACK, the observation kernel is deterministic and given by $B(y|\tau,\theta)=\mathbb{I}\{y=\tau\}$, where $\mathbb{I}$ denotes the indicator function.
The instantaneous cost is defined as
%$c(\tau,\theta,a)\coloneqq c_{\rm s}(\tau)+c_{\rm a}(a),$
\[
 c(\tau,\theta,a)\coloneqq c_{\rm s}(\tau)+c_{\rm a}(a),
\]
which captures the trade-off between estimation performance and the cost associated with the scheduling action.
We consider an infinite-horizon discounted cost criterion with discount factor $\gamma\in(0,1)$.
The resulting POMDP is fully characterized by the tuple $(\mcal{X},\mcal{A},\mcal{Y},P,B,c,\gamma,(\pt,\pc))$.

To facilitate analysis, we consider the equivalent belief MDP formulation.
Let 
$\Delta(\iTheta) \coloneqq \{\beta \in \R^{M+1} : \beta(\theta) \geq 0,\ \sum_{\theta \in \iTheta}\beta(\theta) = 1\}$
denote the probability simplex over $\iTheta$, and let $e_i\in\Delta(\iTheta)$ denote the unit vector whose $i$th entry is one, i.e., the belief that the channel mode is $i$ with probability one.
The belief regarding the channel mode, $\beta_t \in \Delta(\iTheta)$, is defined as the conditional distribution of $\theta_t$ given the holding time and action history, with the initial belief $\beta_0 = p_c$.
Given the current state $(\tau_t, \beta_t)$, action $a_t$, and observation $y_t = \tau_{t+1}$, the belief is updated by Bayes' rule $\beta_{t+1} = T(\tau_t, \beta_t, y_t, a_t)$ where
\[
 T(\tau, \beta, y, a)(\theta) \coloneqq \dfrac{K(\tau, \theta, y, a)\hat{\beta}(\theta; \beta, a)}{\sigma(\tau, \beta, y, a)}
\]
with the predictive belief, the composite kernel, and the observation likelihood
\[
\left\{
\begin{array}{ll}
 \hat{\beta}(\theta; \beta, a)\hs &\coloneqq \sum_{\phi \in \iTheta}\Pc(\theta | \phi, a)\beta(\phi),\\
 K(\tau, \theta, y, a)\hs &\coloneqq \sum_{\tau' \in \mcal{T}} B(y | \tau', \theta)\Ph(\tau' | \tau, \theta, a),\\
 \sigma(\tau, \beta, y, a)\hs & \coloneqq \sum_{\theta \in \iTheta} K(\tau, \theta, y, a)\hat{\beta}(\theta; \beta, a),
\end{array}
\right.
\]
respectively.
The belief MDP has the augmented state space $\mcal{X}_{\rm b} \coloneqq \mcal{T} \times \Delta(\iTheta)$.
Since the instantaneous cost is independent of $\theta$, the expected instantaneous cost under belief $\beta$ is given by $c(\tau, \beta, a) \coloneqq \sum_{\theta \in \iTheta}c(\tau, \theta, a)\beta(\theta)=c_{\rm s}(\tau)+c_{\rm a}(a)$.
The belief MDP is thus described by the tuple $(\mcal{X}_{\rm b}, \mcal{A}, \mcal{Y}, P, B, c, \gamma,(\pt, \beta_0))$.
Our objective is to find an optimal belief-dependent policy $\pi(a | \tau, \beta)$ that minimizes the infinite-horizon discounted cumulative cost
\[
\textstyle{
 J = \Exp_\pi \left[\sum_{t=0}^\infty \gamma^t c(\tau_t, \beta_t, a_t)\right].
}
\]

\if0
When $M = 1$, the belief can be identified with the scalar $\beta(1)\in[0,1]$, as in~\cite{sasahara2026structural}.
When $M \geq 2$, the belief is a vector on the simplex, on which the MLR order is only a partial oeder. This is the main technical difference from the binary case, and it affects the characterization of the optimal policy, as disscussed in Section~\ref{subsec:threshold}.
\fi

A subtle technical issue arises from the fact that the state space is countably infinite and the cost function becomes unbounded when the system matrix $\rmA$ is unstable, i.e., $\rho(\rmA)>1$.
To keep the focus on our main objective, we impose the following assumption, which is standard in the literature to guarantee convergence in the fully observable setting (e.g.,~\cite[Assumption~3]{wei2023double}).
\begin{assum}\label{assum:success_trans_prob}
    %The minimum successful transmission probability satisfies
    Let $\ul{\lambda}\coloneqq\min_{\theta\in\iTheta,a\in\mcal{A}}\lambda(\theta,a)$.
    The successful transmission probability satisfies
    $(1-\ul{\lambda})\rho(\rmA)^2<1.$
\end{assum}
Under Assumption~\ref{assum:success_trans_prob}, we can derive the corresponding Bellman equation in the partially observable setting.
\begin{prop}\label{prop:Bellman_equation}
    Let Assumption~\ref{assum:success_trans_prob} hold.
    Then there exists a $Q$-function that satisfies the Bellman equation
    %Then there exists a value function $V(\tau,b)\coloneqq \min_{a\in\mcal{A}}Q(\tau,b,a)$ where the $Q$-function satisfies the Bellman equation
    $\mathfrak{T}Q=Q$ where $\mathfrak{T}$ denotes the Bellman operator defined by
    \[
    \begin{array}{l}
     (\mathfrak{T}Q)(\tau, \beta, a) \coloneqq c(\tau, \beta, a)\\
     \textstyle{
     \quad + \gamma \sum_{y \in \mcal{Y}} \min_{a' \in \mcal{A}}Q(y, T(\tau, \beta, y, a), a')\sigma(\tau, \beta, y, a).
     }
    \end{array}
    \]
%    \[
%     Q(\tau,b,a)=c(\tau,b,a)+\gamma\sum_{y\in\mcal{Y}}V(y,T(\tau,b,y,a))\sigma(\tau,b,y,a).
%    \]
    Accordingly, the value function and the optimal policy are given by
    $V(\tau,\beta)= \min_{a\in\mcal{A}}Q(\tau,\beta,a)$ and $\pi(\tau,\beta)=\argmin_{a\in\mcal{A}}Q(\tau,\beta,a),$
    %\[
    %V(\tau,\beta)= \min_{a\in\mcal{A}}Q(\tau,\beta,a)
    %\]
    %and
    %\[
    % \pi(\tau,\beta)=\argmin_{a\in\mcal{A}}Q(\tau,\beta,a),
    %\]
    respectively.
\end{prop}
%The proof is provided in Appendix~\ref{sec:app1}.
\begin{proof}
The proof is provided in Appendix~\ref{app:convergence}.
\end{proof}

\section{Monotonicity Analysis}
\label{sec:mono}

Existing studies have revealed that, under fully observable settings, the value function exhibits monotonicity properties with respect to both the holding time and the channel mode~\cite{leong2015optimality,qi2017optimal,wu2018optimal,wu2020learning,wei2023double,sun2024optimal}.
The underlying intuition is that the system performance degrades as the holding time becomes longer or as the channel mode deteriorates, which consequently worsens the value function.
Such monotonicity properties often serve as a basis for establishing the threshold structure of optimal policies, whereby the optimal action switches when the system state crosses certain critical values.
This structural result not only provides valuable insight into the nature of the optimal policy but also significantly reduces the computational complexity of policy computation and implementation~\cite{roy2021online,nakhleh2022deeptop}.
The objective of this section is to extend this line of analysis to our partially observable setting and investigate whether similar monotonicity properties can be established for the belief-state value function.
%In particular, we aim to characterize conditions under which the optimal policy admits a threshold-type structure despite the presence of partial observability.

\subsection{Failure of TP2 in Holding-Time Transition Kernel}

A common approach to monotonicity analysis for POMDPs is to exploit the TP2 properties of the transition kernels.
It is well known that, if the state transition kernel $P$ and the observation kernel $B$ are TP2 for all actions, then the value function inherits a monotonicity property, provided that the instantaneous cost function is monotone (see Prop.~\ref{prop:monotonicity_cost} for our setting)~\cite[Sec.~12.2]{krishnamurthy2025partially}.
Moreover, since the product of TP2 kernels remains TP2, it suffices to examine the TP2 properties of the individual kernels $\Ph,\Pc,B$.

However, as pointed out in~\cite{liu2022rollout,sun2025optimal}, the holding-time transition kernel $\Ph$ is \emph{never} TP2 in $(\tau,\tau')$.
This fact can be readily verified by a simple counterexample.
Specifically, consider $(\tau_1,\tau'_1)=(0,0)$ and $(\tau_2,\tau'_2)=(2,1)$.
Then
\begin{equation}\label{eq:cross_difference}
\begin{array}{l}
 \Ph(\tau'_1|\tau_1)\Ph(\tau'_2|\tau_2) - \Ph(\tau'_2|\tau_1)\Ph(\tau'_1|\tau_2)\\
 = -(1-\lambda)\lambda<0
\end{array}
\end{equation}
where the dependence on $\theta$ and $a$ is omitted for notational simplicity.
Since TP2 requires this cross-difference to be nonnegative, the kernel $\Ph$ fails to satisfy the TP2 property.
As a consequence, standard TP2-based monotonicity arguments do not directly apply, which has hindered the investigation of monotonicity properties in partially observable settings involving holding-time dynamics.

\subsection{State-Space Folding}

\begin{figure}[t]
  \centering
  \includegraphics[width=0.98\linewidth]{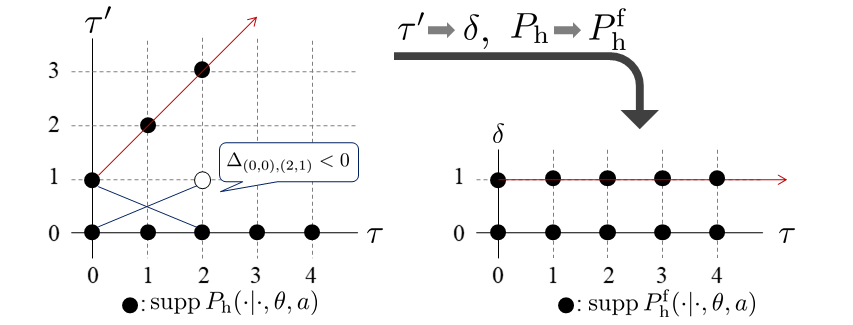}
  \caption{
  State-space folding.
  }
  \label{fig:state_space_folding}
\end{figure}

The key observation is that this non-TP2 behavior is not intrinsic to the transition kernel itself, but stems from the structure of ${\rm supp}\,\Ph(\cdot|\cdot,\theta,a)$, as illustrated in the left part of Fig.~\ref{fig:state_space_folding}, where $\Delta_{(0,0),(2,1)}$ denotes the cross-difference in~\eqref{eq:cross_difference}.

Our core idea, termed \emph{state-space folding}, is to fold the space of the subsequent state so as to collapse states outside ${\rm supp}\,\Ph(\cdot|\cdot,\theta,a)$ and to conduct the monotonicity analysis on the resulting folded space.
Specifically, we introduce a binary set $\mcal{D}\coloneqq\{0,1\}$, representing transmission success and failure, respectively, and define the transition kernels on the folded space as
\[
\begin{array}{l}
 \Pfh(\delta|\tau,\theta,a)  \coloneqq \left\{
 \begin{array}{ll}
 \Ph(0|\tau,\theta,a), & {\rm if}\ \delta=0,\\
 \Ph(\tau+1|\tau,\theta,a), & {\rm if}\ \delta=1,
 \end{array}
 \right.\\
 \Bf(\zeta|\delta,\theta) \coloneqq \left\{
 \begin{array}{ll}
 1, & {\rm if}\ \delta=\zeta,\\
 0, & {\rm otherwise}.
 \end{array}
 \right.
\end{array}
\]
This construction yields the composite kernel
\[
\textstyle{
 \Kf(\tau,\theta,\zeta,a) \coloneqq \sum_{\delta\in\mcal{D}}\Bf(\zeta|\delta,\theta)\Pfh(\delta|\tau,\theta,a).
 }
\]
The right part of Fig.~\ref{fig:state_space_folding} illustrates the folding operation that removes states outside the support.
Note that the original observed signal is recovered by $y=0$ if $\zeta=0$ and $y=\tau+1$ if $\zeta=1$.
We denote this value by $y(\tau,\zeta)$ with abuse of notation.

The following proposition establishes the equivalence of the original and folded kernels under the above correspondence between observations.
\begin{prop}\label{prop:K_identical}
The kernels satisfy $K(\tau,\theta,y(\tau,\zeta),a)=\Kf(\tau,\theta,\zeta,a)$ for any $\tau \in \mcal{T}, \theta \in \iTheta, \zeta\in \mcal{D}, a\in\mcal{A}$.
    %\[
    % K(\tau,\theta,y(\tau,\zeta),a)=\Kf(\tau,\theta,\zeta,a).
    %\]
\end{prop}
\begin{proof}
    %$\Kf(\tau,\theta,\zeta,a)=\Pfh(y(\tau,\zeta)|\tau,\theta,a)=K(\tau,\theta,y(\tau,\zeta),a)$.
    From the definition of $B$, we have $K(\tau,\theta,y,a)=\Ph(y|\tau,\theta,a).$
    When $\zeta=0$, $\Kf(\tau,\theta,0,a)=\Pfh(0|\tau,\theta,a)=\Ph(0|\tau,\theta,a).$
    When $\zeta=1$, 
    $\Kf(\tau,\theta,1,a)=\Pfh(1|\tau,\theta,a)=\Ph(\tau+1|\tau,\theta,a).$
\end{proof}

This transformed kernel induces the Bayesian update and the observation likelihood over the folded space given by
\[
\begin{array}{ll}
 %\Tf(\tau,b,\zeta,a) \hs & \coloneqq \Kf(\tau,1,\zeta,a)\hat{\beta}(1;b,a)/\sigmaf(\tau,b,\zeta,a),\\
  \Tf(\tau,\beta,\zeta,a)(\theta) \hs & \coloneqq \dfrac{\Kf(\tau,\theta,\zeta,a)\hat{\beta}(\theta;\beta,a)}{\sigmaf(\tau,\beta,\zeta,a)},\\
 \sigmaf(\tau,\beta,\zeta,a) \hs & \coloneqq \sum_{\theta\in\iTheta} \Kf(\tau,\theta,\zeta,a)\hat{\beta}(\theta;\beta,a).
\end{array}
\]

The Bellman operator can then be rewritten by
\begin{equation}\label{eq:Bellman_folded}
\begin{array}{l}
 (\mathfrak{T}Q)(\tau,\beta,a) = c(\tau,\beta,a)\\
 \quad \displaystyle{
 +\gamma\sum_{\zeta\in\mcal{D}}\min_{a'\in\mcal{A}}Q(y(\tau,\zeta),\Tf(\tau,\beta,\zeta,a),a')\sigmaf(\tau,\beta,\zeta,a).
 }
\end{array}
\end{equation}

It should be noted that this folding operation does not transform the state space itself; rather, it only affects the subsequent state space and the observation space.
Therefore, this is not a transformation of the POMDP itself, but merely a modification of the transition kernels.

\subsection{Monotonicity of Value Function}

We examine the TP2 properties of the transformed kernels.

\begin{lem}\label{lem:folded_TP2}
The kernel $\Pfh(\delta | \tau, \theta, a)$ is TP2 in $(\delta, \tau)$ and $(\delta, \theta)$.
The kernel $\Bf(\zeta | \delta, \theta)$ is TP2 in $(\zeta, \delta)$.
Further, the kernel $\Kf(\tau, \theta, \zeta, a)$ is TP2 in $(\tau, \zeta)$ and $(\theta, \zeta)$.
\end{lem}
\begin{proof}
The proof is provided in Appendix~\ref{app:folded_TP2}.
\end{proof}

These properties lead to the monotonicity of the belief update and the observation likelihood.
\begin{lem}\label{lem:folded_Bayes}
Let Assumption~\ref{assum:mode_TP2} hold.
The Bayesian update over the folded space $\Tf(\tau, \beta, \zeta, a)$ is MLR increasing in $\beta$, and satisfies $\Tf(\tau_1, \beta, \zeta_1, a) \leq_{\rm r} \Tf(\tau_2, \beta, \zeta_2, a)$ for $\tau_1 \leq \tau_2$ and $\zeta_1 \leq \zeta_2$.
The observation likelihood over the folded space satisfies $\sigmaf(\tau_1, \beta_1, \cdot, a) \leq_{\rm r} \sigmaf(\tau_2, \beta_2, \cdot, a)$ for $\tau_1 \leq \tau_2$ and $\beta_1 \leq_{\rm r} \beta_2$.
\end{lem}
\begin{proof}
First, since $\Tf$ is independent of $\tau$, it is monotonically increasing with respect to $\tau$. By Assumption~\ref{assum:mode_TP2} and Lemma~\ref{lem:TP2_transformation}, $\hat{\beta}(\cdot; \beta, a)$ is MLR increasing with respect to $\beta$. Since $\Kf$ is TP2 with respect to $(\theta, \zeta)$ by Lemma~\ref{lem:folded_TP2}, it follows from Lemma~\ref{lem:Bayes_order_preservation} that $\Tf$ is MLR increasing with respect to $\beta$. Furthermore, by Lemma~\ref{lem:Bayes_order_preservation}, $\Tf$ is monotonically increasing with respect to $\zeta$.

Next, since $\Kf(\tau, \theta, \zeta, a)$ is independent of $\tau$ by construction, so is $\sigmaf(\tau, \beta, \zeta, a)$.
Furthermore, since $\sum_{\zeta \in \mcal{D}} \Kf(\tau, \theta, \zeta, a) = 1$, $\Kf(\tau, \cdot, \cdot, a)$ is a stochastic kernel from $\iTheta$ to $\mcal{D}$, which is TP2 in $(\theta,\zeta)$ by Lemma~\ref{lem:folded_TP2}.
Since $\hat{\beta}(\cdot; \beta, a)$ is MLR increasing in $\beta$, it follows from Lemma~\ref{lem:TP2_transformation} that $\sigmaf(\tau, \beta, \cdot, a)$, the distribution induced by this kernel from $\hat{\beta}(\cdot; \beta, a)$, is also MLR increasing in $\beta$.
Combining these observations yields the claim.
\end{proof}

From these results, we can derive the monotonicity of the value function, which is the main objective of this section.

\begin{theorem}\label{thm:monotonicity}
Under Assumptions~\ref{assum:mode_TP2} and~\ref{assum:success_trans_prob}, the value function $V(\tau, \beta)$ is increasing in $\tau$ and MLR increasing in $\beta$.
Furthermore, the $Q$-function $Q(\tau, \beta, a)$ is also increasing in $\tau$ and MLR increasing in $\beta$ for any $a \in \mathcal{A}$.
\end{theorem}
\begin{proof}
Let $Q_0 = 0$ and define $Q_{n+1} \coloneqq \mathfrak{T} Q_n$ inductively.
We will prove this by induction. 
Assume that $Q_n(\tau, \beta, a)$ is monotonically increasing with respect to $\tau$ and MLR increasing with respect to $\beta$.
Since $\Tf(\tau, \beta, \zeta, a)$ is increasing with respect to $(\tau, \beta, \zeta)$ by Lemma~\ref{lem:folded_Bayes} and $y(\tau, \zeta)$ is monotonically increasing with respect to $(\tau, \zeta)$, $Q_n(y(\tau, \zeta), \Tf(\tau, \beta, \zeta, a), a')$ is monotonically increasing with respect to $(\tau, \beta, \zeta)$.
Since minimization preserves monotonicity, $\min_{a'} Q_n(y(\tau, \zeta), \Tf(\tau, \beta, \zeta, a), a')$ is also monotonically increasing with respect to $(\tau, \beta, \zeta)$. 
By Lemmas~\ref{lem:MLR_dom_FSD} and~\ref{lem:folded_Bayes}, $\gamma \sum_{\zeta \in \mcal{D}} \min_{a'} Q_n(y(\tau, \zeta), \Tf(\tau, \beta, \zeta, a), a') \sigmaf(\tau, \beta, \zeta, a)$
is monotonically increasing with respect to $\tau$ and MLR increasing with respect to $\beta$.
Since summation preserves monotonicity, it follows from Prop.~\ref{prop:monotonicity_cost} and~\eqref{eq:Bellman_folded} that $Q_{n+1}(\tau, \beta, a)$ is monotonically increasing with respect to $\tau$ and MLR increasing with respect to $\beta$. Therefore, $Q$, which is the limit of $Q_n$, is also monotonically increasing with respect to $\tau$ and MLR increasing with respect to $\beta$, and the same holds for $V(\tau, \beta)$.
\end{proof}

\section{Threshold Policies for Optimal Stopping}
\label{sec:alg}

Having established the monotonicity of the value function, we now investigate its implications for the structure of optimal scheduling policies.
In general, monotonicity of the $Q$-function for each action alone does not guarantee monotonicity of the optimal policy, since the latter depends on the differences in the $Q$-function across actions.
An important class of problems in which the established monotonicity directly translates into a structural property of the optimal policy is optimal stopping~\cite[Chap. 13]{krishnamurthy2025partially}.
In this section, we characterize the threshold structure of the optimal stopping policy and develop a policy design algorithm that exploits this structure.

\subsection{Threshold Structure of Optimal Stopping Policy}\label{subsec:threshold}

We hereinafter consider a binary action space $\mcal{A}=\{0,1\}$, where $0$ and $1$ correspond to continuation and stopping, respectively.
Once $a=1$ is selected, the process terminates immediately and incurs a stopping cost $c_{\rm a}(1)=c_{\rm stop}\in\mathbb{R}$.
Without loss of generality, we assume $c_{\rm a}(0)=0$.
Optimal stopping has been used to analyze channel switching in wireless communications~\cite{liu2014stay}.
In the present setting, stopping can represent a permanent switch from an unreliable communication channel to a reliable but more expensive backup channel.
Switching too early incurs unnecessary communication costs, whereas delaying the switch exposes the remote estimator to prolonged packet losses.
If switching immediately restores the estimation performance and the subsequent operating cost is independent of the current holding time and channel belief, the switching cost and the discounted cumulative cost of operating the backup channel can be incorporated into the constant stopping cost $c_{\rm stop}$.

Under this setting, the Bellman equation is given by
\[
\left\{
\begin{array}{l}
     Q(\tau,\beta,0)\coloneqq c(\tau,\beta,0)\\
     \quad+\gamma\sum_{y\in\mcal{Y}}\min_{a'\in\mcal{A}}Q(y,T(\tau,\beta,y,0),a')\sigma(\tau,\beta,y,0),\\
    Q(\tau,\beta,1)\coloneqq c_{\rm stop}.
\end{array}
\right.
\]
%Accordingly, the optimal policy is characterized by selecting the action that minimizes the set $\{Q(\tau,b,0),Q(\tau,b,1)\}$.
%Accordingly, the optimal policy is characterized by selecting the action that minimizes the set $\{Q(\tau,\beta,0),c_{\rm stop}\}$.
Accordingly, the optimal policy selects the action with the lower cost from the set $\{Q(\tau,\beta,0),c_{\rm stop}\}$, with ties resolved in favor of stopping.

As we show below, the monotonicity of the continuation cost, together with the constant stopping cost, implies a threshold structure of the optimal stopping policy.
When $M = 1$, the belief is a scalar, and Theorem~\ref{thm:monotonicity} yields a single threshold for each holding time~\cite{sasahara2026structural}.
On the other hand, when $M \geq 2$, the MLR order is only a partial order on $\Delta(\iTheta)$.
Therefore, monotonicity alone cannot reduce the optimal policy to a scalar threshold. Thus, following~\cite[Sec.~12.3]{krishnamurthy2025partially}, we consider a line segment on which the MLR order becomes a total order.
For $i \in \{0,M\}$ and $\bar{\beta} \in \Delta(\iTheta)$ such that $\bar{\beta}(i) = 0$, we define the line segment connecting $\bar{\beta}$ and the vertex $e_i$ as 
\[
 L(e_i,\bar{\beta})\coloneqq\{(1-\epsilon)\bar{\beta}+\epsilon e_i:\epsilon\in[0,1]\}.
\]

\begin{lem}\label{lem:line_order}
The following hold.
\begin{enumerate}
    \item[(a)] For any $\beta \in \Delta(\iTheta)$, $ e_0 \leq_{\rm r} \beta \leq_{\rm r} e_M$.
    \item[(b)] $e_0 \leq_{\rm r} e_1 \leq_{\rm r} \cdots \leq_{\rm r} e_M$.
    \item[(c)] Under the assumption that $\bar{\beta}(M) = 0$, let $\beta_\epsilon \coloneqq (1-\epsilon)\bar{\beta}+\epsilon e_M$. Then if $\epsilon_1 \leq \epsilon_2$, we have $\beta_{\epsilon_1} \leq_{\rm r} \beta_{\epsilon_2}$. Similarly, assuming $\bar{\beta}(0) = 0$, let $\beta_\epsilon \coloneqq (1 - \epsilon) \bar{\beta} + \epsilon e_0$. Then $\beta_{\epsilon_2} \leq_{\rm r} \beta_{\epsilon_1}$ for any $\epsilon_1 \leq \epsilon_2$.
    \item[(d)] For each $i \in \{0,M\}$, any $\beta \in \Delta(\iTheta) \setminus \{e_i\}$ lies on $L(e_i, \bar{\beta})$, where $\bar{\beta} \coloneqq (\beta - \beta(i) e_i) / (1 - \beta(i))$.
    %and $\epsilon = \beta(i)$.
\end{enumerate}
\end{lem}
\begin{proof}
The proof is provided in Appendix~\ref{app:line_order}.
\end{proof}

Let $\pi(\tau, \beta)$ denote the optimal policy and define the stopping and continuation regions by
\[
 \mcal{R}_1(\tau) \coloneqq \{\beta \in \Delta(\iTheta) : \pi(\tau, \beta) = 1\}, \mcal{R}_2(\tau) \coloneqq \Delta(\iTheta) \setminus \mcal{R}_1(\tau).
\]

\begin{theorem}\label{thm:threshold}
    Let Assumptions~\ref{assum:mode_TP2} and~\ref{assum:success_trans_prob} hold.
    In the optimal stopping setting, the optimal strategy satisfies the following.
    \begin{enumerate}
         \item[(a)] $\pi(\tau,\cdot)$ is increasing in $\epsilon$ on each line segment $L(e_M,\bar{\beta})$ and decreasing in $\epsilon$ on each line segment $L(e_0,\bar{\beta}')$.
        \item[(b)] If $\mcal{R}_1(\tau)$ is nonempty, then $e_M \in \mcal{R}_1(\tau)$, and $\mcal{R}_1(\tau)$ is path-connected. Similarly, if $\mcal{R}_2(\tau)$ is nonempty, then $e_0 \in \mcal{R}_2(\tau)$, and $\mcal{R}_2(\tau)$ is path-connected. Further, for each line segment with $\mcal{R}_1(\tau) \cap L(e_M, \bar{\beta}) \neq \emptyset$, letting $\epsilon_{\rm th}(\tau, \bar{\beta}) \coloneqq \inf \{\epsilon \in [0,1]: \beta_\epsilon \in \mcal{R}_1(\tau)\}$, we have $\pi(\tau, \beta_\epsilon) = 1$ if $\epsilon > \epsilon_{\rm th}(\tau, \bar{\beta})$ and $\pi(\tau, \beta_\epsilon) = 0$ if $\epsilon < \epsilon_{\rm th}(\tau, \bar{\beta})$.
        \item[(c)] If neither $\mcal{R}_1(\tau)$ nor $\mcal{R}_2(\tau)$ is empty, there exists $i^\ast(\tau) \in \{0, \ldots, M-1\}$ such that $e_0, \ldots, e_{i^\ast(\tau)} \in \mcal{R}_2(\tau)$ and $e_{i^\ast(\tau)+1}, \ldots, e_M \in \mcal{R}_1(\tau)$.
        \item[(d)] If $\tau_1 \leq \tau_2$, then $\mcal{R}_1(\tau_1) \subset \mcal{R}_1(\tau_2)$.
    \end{enumerate}
\end{theorem}
\begin{proof}
The proof is provided in Appendix~\ref{app:threshold}.
\end{proof}

\if0
\begin{rem}
For fixed $\tau$, since the action set is binary, the MLR decreasing property of $\Delta Q(\tau,\beta)$ implies that $Q(\tau,\beta,a)$ is submodular in $(\beta,a)$ on each line segment under the MLR order.
Thus, Theorem~\ref{thm:threshold}~(a) also follows from Topkis' monotonicity theorem~\cite[Theorem 10.2]{krishnamurthy2025partially}, by the same argument as in the binary case in~\cite{sasahara2026structural}.
\end{rem}
\fi

Theorem~\ref{thm:threshold} shows that the optimal stopping policy is characterized by the thresholds $\epsilon_{\rm th} (\tau, \bar{\beta})$ on each line segment.
These thresholds define a switching curve $\Gamma (\tau)$ on the belief simplex, replacing the scalar threshold in the binary case.
%Intuitively, the longer the holding time and the further the belief shifts toward the unfaborable mode, the smaller the expected gain from continuing.
Thus, stopping becomes optimal once the belief exceeds $\Gamma (\tau)$. 
From Theorem~\ref{thm:threshold}~(d), $\epsilon_{\rm th}(\tau, \bar{\beta})$ is decreasing in $\tau$, and hence $\Gamma(\tau)$ moves monotonically toward $e_0$ as $\tau$ increases, and the index $i^\ast(\tau)$ in (c) represents how $\Gamma (\tau)$ partitions the vertices of the simplex.
From an implementation perspective, it is sufficient to maintain switching curves for each holding time rather than the optimal behavior across the entire belief space.
%When $M = 1$, the line segment $L(e_1, e_0)$ coincides with the entire simplex and $\epsilon = \beta(1)$, so Theorem~\ref{thm:threshold}~(i) reduces to the threshold structure described in~\cite{sasahara2026structural}.

%\section{Scheduling Policy Design Algorithm}

\subsection{Structured Stopping Policy Design}\label{subsec:structured_policy}
\subsubsection{Parameterized Family of Threshold Policies}
The threshold structure established in Section~\ref{subsec:threshold} not only provides insight into the optimal stopping policy but also offers a means of simplifying policy computation.
In general, exact solution methods for finite-horizon POMDPs, such as value iteration with incremental pruning~\cite{cassandra1997incremental}, can become computationally prohibitive as the number of states grows.
One promising approach to alleviating this computational burden is to exploit known structural properties of optimal policies to restrict the policy search space~\cite{roy2021online,nakhleh2022deeptop}.
In particular, for POMDPs admitting threshold policies, a simulation-based approach has been proposed in which the search is restricted to a parameterized family of threshold policies and the parameters are optimized using simulated sample paths~\cite{krishnamurthy2025partially}.

Following this approach, we consider a parameterized family of stopping policies designed to preserve the monotonicity properties
established in Theorem~\ref{thm:threshold}.
For a weight function $\eta : \iTheta \to \R$ and a threshold function $\psi : \mcal{T} \to \R$, define
\[
 \pi_{\eta, \psi}(\tau, \beta) \coloneqq
 \left\{
 \begin{array}{ll}
      1, & {\rm if}\ \langle \eta, \beta\rangle \geq \psi(\tau), \\
      0, & {\rm otherwise,}
 \end{array}
 \right.
\]
where $\langle \eta, \beta \rangle \coloneqq \sum_{\theta \in \iTheta}\eta(\theta)\beta(\theta)$.
The quantity $\langle \eta, \beta \rangle$ can be regarded as a scalar metric representing the degree of channel degradation under the belief, and this policy stops when this metric reaches or exceeds a threshold depending on the holding time.
This parameterization has two advantages.
First, the monotonicity properties of the optimal policy can be enforced through simple constraints on $\eta$ and $\psi$.
Second, by sharing the weight function $\eta$ across all holding times, the stopping boundaries on the belief simplex can be represented by a family of parallel hyperplanes, thereby substantially reducing the number of parameters to be optimized.

To preserve the monotonicity properties established in Theorem~\ref{thm:threshold}, we require $\eta$ to be increasing in $\theta$ and $\psi$ to be decreasing in $\tau$.
These constraints can be enforced through an unconstrained parameterization using the softplus function ${\rm sp}(z) \coloneqq \log(1 + e^{z})$.
Fix a truncation level $\tau_{\max} \in \mcal{T}$.
For a parameter vector $\vartheta \coloneqq (u_1, \ldots, u_M, v_0, z_1, \ldots ,z_{\tau_{\max}}) \in \R^{n_\vartheta}$ with $n_\vartheta\coloneqq M+\tau_{\max}+1$, define
\[
 \eta_\vartheta(\theta) \coloneqq \sum_{k = 1}^{\theta}{\rm sp}(u_k), \quad
 \psi_\vartheta(\tau) \coloneqq v_0 - \sum_{k = 1}^{\min\{\tau,\tau_{\max}\}}{\rm sp}(z_k),
\]
where an empty sum is defined to be zero.
Since ${\rm sp}(z) > 0$, both functions satisfy the required monotonicity conditions for any $\vartheta$.
Moreover, $\psi_\vartheta$ remains constant for $\tau \geq \tau_{\max}$.
The normalization $\eta_\vartheta(0)=0$ removes the additive
redundancy in the parameterization, since adding the same
constant to both $\eta$ and $\psi$ leaves the policy unchanged
by virtue of $\sum_{\theta\in\iTheta}\beta(\theta)=1$.

The resulting family of policies is given by
\[
 \Pi \coloneqq \{\pi_\vartheta = \pi_{\eta_\vartheta,\psi_\vartheta} : \vartheta \in \R^{n_\vartheta}\}.
\]
For each $\tau\in\mcal{T}$, let $\mcal{R}_1^\vartheta(\tau)$ and $\mcal{R}_2^\vartheta(\tau)$ denote the stopping and continuation regions of $\pi_\vartheta$, respectively.
The following proposition shows that every policy belonging to $\Pi$ satisfies the structure described in Theorem~\ref{thm:threshold}.
\begin{prop}\label{prop:structured_class}
    For any $\vartheta \in \R^{n_\vartheta}$, $\mcal{R}_1^\vartheta(\tau)$ and $\mcal{R}_2^\vartheta(\tau)$ satisfy (a) through (d) of Theorem~\ref{thm:threshold}.
\end{prop}
\begin{proof}
    Let $\beta_1 \leq_{\rm r} \beta_2$. MLR dominance implies first-order stochastic dominance (FSD)~\cite[Theorem~11.3]{krishnamurthy2025partially}, and since $\eta_\vartheta$ is monotonically increasing, by Lemma~\ref{lem:MLR_dom_FSD}, $\langle \eta_\vartheta, \beta_1 \rangle \leq \langle \eta_\vartheta, \beta_2 \rangle$.
    Therefore, if $\beta_1 \in \mcal{R}_1^\vartheta(\tau)$, then $\beta_2 \in \mcal{R}_1^\vartheta(\tau)$ and $\mcal{R}_1^\vartheta(\tau)$ is an upper set, while $\mcal{R}_2^\vartheta(\tau)$ is a lower set.
    Furthermore, since $\psi_\vartheta$ is monotonically decreasing, if $\beta \in \mcal{R}_1^\vartheta(\tau_1)$, then for any $\tau_2 \geq \tau_1$, we have $\langle \eta_\vartheta, \beta \rangle \geq \psi_\vartheta(\tau_1) \geq \psi_\vartheta(\tau_2)$, so $\beta \in \mcal{R}_1^\vartheta(\tau_2)$. 
    Since the proof of Theorem~\ref{thm:threshold} relies solely on the facts that the stopping region is an upper set and that it is nested with respect to the holding time, the claim follows by the same line of reasoning.
\end{proof}

Note that, for each holding time $\tau$, $\mcal{R}_1^\vartheta(\tau)$ is the intersection of the belief simplex with a single half-space.
Moreover, since the weight function $\eta_\vartheta$ is shared across all holding times, the corresponding hyperplanes are parallel.
For $M \geq 2$, these geometric restrictions become stronger than the monotonicity properties established in Theorem~\ref{thm:threshold}.
Accordingly, $\Pi$ should be regarded as a structure-preserving approximation of the optimal policy.
The performance of the resulting policies is evaluated numerically in Section~\ref{sec:sim}.

\subsubsection{Smoothing of Threshold Policies}\label{subsec:smoothing}
Since small perturbations of $\vartheta$ may leave all actions along simulated trajectories unchanged, we introduce a stochastic relaxation of $\pi_\vartheta$ to facilitate gradient estimation.
Specifically, define
\begin{equation}\label{eq:smoothed_policy}
 \pi_{\vartheta,\nu}(1 \mid \tau,\beta) \coloneqq
 {\rm sig}\left(
 \frac{\langle \eta_\vartheta,\beta\rangle-\psi_\vartheta(\tau)}
 {\nu}\right),
\end{equation}
where ${\rm sig}(z) \coloneqq 1/(1+e^{-z})$ is the sigmoid function and $\nu>0$ is the temperature parameter.
For any $\nu>0$, the stopping probability is smooth in $\vartheta$ and converges to $\pi_\vartheta(\tau,\beta)$ as $\nu \to 0$ whenever $\langle \eta_\vartheta,\beta\rangle \neq \psi_\vartheta(\tau)$.

To balance the smoothness of the relaxation and its fidelity to the deterministic policy, we employ a geometric annealing schedule when optimizing the objective function $J_\nu(\vartheta) \coloneqq J(\pi_{\vartheta,\nu})$.
Specifically, for a total of $K$ iterations, the temperature at iteration $k$ is given by
\begin{equation}\label{eq:annealing}
 \nu_k \coloneqq \nu_0
 \left(\frac{\nu_{\min}}{\nu_0}\right)^{k/(K-1)},
 \quad k = 0,\ldots,K-1.
\end{equation}
Upon completion, we return the deterministic policy $\pi_\vartheta$ with the optimized parameters.

\subsubsection{Policy Optimization via SPSA}\label{subsec:SPSA}

We employ SPSA~\cite{spall1992multivariate} to minimize $J_\nu(\vartheta)$.
SPSA estimates the gradient by simultaneously perturbing all parameters along a randomly chosen direction, requiring only two objective function evaluations per iteration regardless of the parameter dimension $n_\vartheta$.
This feature makes SPSA particularly attractive for the present problem, where an analytical expression for the gradient is not readily available and the parameter dimension grows linearly with $M$ and $\tau_{\max}$.

The procedure of SPSA is summarized in Algorithm~\ref{alg:SPSA}.
Let $\hat{J}_\nu (\vartheta)$ denote a simulation-based estimate
of $J_\nu(\vartheta)$ under the policy $\pi_{\vartheta,\nu}$.
At iteration $k$, a random perturbation vector $\xi_k \in \{-1,1\}^{n_\vartheta}$ is generated with independent components taking the values $-1$ and $1$ with equal probability.
The gradient estimate is then given by
\begin{equation}\label{eq:SPSA_gradient}
 \hat{g}_k \coloneqq \frac{\hat{J}_{\nu_k}(\vartheta_k + \kappa_k \xi_k) - \hat{J}_{\nu_k}(\vartheta_k - \kappa_k \xi_k)}{2 \kappa_k} \xi_k,
\end{equation}
where $\kappa_k>0$ is the perturbation magnitude.
Here, we have used the identity $\xi_k(i)^{-1} = \xi_k(i)$ for each component $\xi_k$.
The parameter vector is updated according to $\vartheta_{k+1} = \vartheta_k - \alpha_k \hat{g}_k,$ where $\alpha_k>0$ is the step size.

\begin{algorithm}[t]
\caption{Structured Policy Search via SPSA}
\label{alg:SPSA}
\begin{algorithmic}[1]
\Require Initial parameter $\vartheta_0$, number of iterations $K$, gains $\alpha_0,\kappa_0,k_0$, temperatures $\nu_0,\nu_{\min}$
\For{$k=0,\ldots,K-1$}
 \State Compute $\nu_k$ by~\eqref{eq:annealing} and $\alpha_k,\kappa_k$ by~\eqref{eq:SPSA_gain}
 \State Draw $\xi_k\in\{-1,1\}^{n_\vartheta}$ uniformly at random
 \State Evaluate $\hat{J}^{\pm}_k\gets\hat{J}_{\nu_k}(\vartheta_k\pm\kappa_k\xi_k)$
 \State $\hat{g}_k\gets(\hat{J}^{+}_k-\hat{J}^{-}_k)\xi_k/(2\kappa_k)$
 \State $\vartheta_{k+1}\gets\vartheta_k-\alpha_k\hat{g}_k$
\EndFor
\State \Return deterministic policy $\pi_{\vartheta_K}$
\end{algorithmic}
\end{algorithm}

An important feature of the proposed procedure is that the monotonicity constraints are enforced by construction.
Consequently, the deterministic policy $\pi_{\vartheta_k}$ associated with each iterate satisfies the structural properties established in Proposition~\ref{prop:structured_class}, regardless of the noise in the gradient estimates.

\section{Simulation}
\label{sec:sim}

We verify the theoretical results and the effectiveness of the proposed method through numerical simulations.
The simulations were implemented using {\tt pomdp\_py}~\cite{zheng2020pomdp_py} and {\tt pomdp-solve} 5.5 and conducted on a computer equipped with an Intel Core Ultra 7 255H processor operating at 2.00 GHz and 32 GB of RAM.

\subsection{Simulation Setting}
\emph{Model:}
We consider a scalar plant with $A = 0.8$, $C = 1$, and $R = 0.3$.
Let the channel mode be $\theta \in \{0, \ldots, M\}$, and let the transmission success probability $\lambda(\theta)$ decrease linearly from $\lambda(0) = 0.9$ to $\lambda(M)$.
The mode deteriorates by one level at each time step with probability $p$, and the worst mode $M$ is assumed to be absorbing.
This channel satisfies Assumption~\ref{assum:mode_TP2}.
To ensure that the average time $M / p$ until the worst mode is reached remains constant regardless of the value of $M$, we set $p = 0.01 M$. 
The discount factor is set to $\gamma = 0.95$.

\emph{Settings:}
In Setting I, we set $Q=3.0$ and $\lambda(M)=0.05$, whereas in Setting II, we set $Q=0.3$ and $\lambda(M)=0.2$. Setting I is designed to make the channel-mode belief particularly important for decision making by increasing the growth rate of the estimation error and reducing the transmission success probability in the worst mode. In Setting II, even a threshold policy based solely on the holding time $\tau$ is nearly optimal.

\emph{Stopping Cost:}
The stopping cost is set to $c_{\rm stop}=L+(U-L)/6$.
Here, $L \coloneqq c_{\rm s}(0) / (1 - \gamma)$ is the value below which immediate stopping is optimal at all states, and $U \coloneqq \sum_{t \geq 0} \gamma^t \Exp[c_{\rm s}(\tau_t) | \tau_0 = \tau_{\max}, \theta_0 = M]$ is the expected discounted cost of continuing forever from the worst mode $M$ and a truncated holding time $\tau_{\max}$.
Placing $c_{\rm stop}$ in the lower part of this interval ensures that the stopping region is neither empty nor the whole simplex.
The resulting values are $c_{\rm stop} = 28.79$ in Setting~I and $c_{\rm stop}=4.82$ in Setting~II.

\emph{SPSA Parameters:}
Following~\cite{spall1998implementation}, the step size and perturbation magnitude are given by
\begin{equation}\label{eq:SPSA_gain}
 \alpha_k \coloneqq \frac{\alpha_0}{(k + 1 + k_0)^{0.602}},\quad \kappa_k \coloneqq \frac{\kappa_0}{(k + 1)^{0.101}},
\end{equation}
The initial parameter is determined as follows.
We first find the best threshold policy $\mathbb{I}\{\tau\geq\bar{k}\}$ based only on the holding time by a one-dimensional search over $\bar{k}$.
We then choose $\vartheta_0$ such that $\eta_{\vartheta_0}(\theta)=3\theta/M$ and $\psi_{\vartheta_0}(\tau)=(\bar{k}-1/2)-\min\{\tau,\tau_{\max}\}$.
This initial policy stops at any belief if $\tau\geq\bar{k}$, and stops earlier for $\tau<\bar{k}$ only when the belief is concentrated on worse modes.
We avoid small values of $\eta_\vartheta$ because the derivative of the softplus function decreases as its argument decreases, and hence the sensitivity of the update is small in the region where $\eta_\vartheta$ is small.

\emph{Compared Methods:}
The following methods are compared to assess the approximation accuracy of the proposed policy, the benefit of exploiting monotonicity, and the trade-off between offline training and online computation.
\begin{itemize}
  \item Exact solution: the optimal policy computed via value iteration with incremental pruning~\cite{cassandra1997incremental} for the model with the holding time truncated at $\tau_{\max}=4$. Varying $\tau_{\max}$ from $2$ to $8$ changed $V(0,e_0)$ by at most $7\times10^{-6}$ in relative terms for $M=1,2,3$.
 \item MLP: a multilayer perceptron that takes $(\tau,\beta)$ as input and outputs the stopping probability, with hidden widths $4$ and $16$. To isolate the effect of the structure, the optimizer and the initial policy are the same as those of the structured policy.
 \item Rollout: an online policy adapted from the rollout approach employed in~\cite{liu2022rollout} for a related sensor scheduling POMDP in which the standard TP2-based monotonicity conditions fail.
 The policy performs an exact one-step lookahead and estimates the subsequent cost under a base policy that stops with probability $q=0.1$ at each time step, using $N=100$ Monte Carlo trajectories with a truncation horizon of $H=60$.
 While it requires no prior training, it incurs online computational costs at each decision epoch.
 \item Structured policy (proposed): the policy class $\Pi$ in Section~\ref{subsec:structured_policy} with $\tau_{\max} = 4$ optimized by Algorithm~\ref{alg:SPSA}. The number of parameters is $n_\vartheta = M + 5$.
\end{itemize}
For the methods that require training, we set $\alpha_0 = 1$, $K = 1500$, $\nu_0 = 0.25$, and $\nu_{\min} = 0.05$, evaluate the objective on $5000$ training trajectories, and perform five runs with different random seeds.

\emph{Evaluation:}
We evaluate all policies using a model without truncation of the holding time, based on a common set of $2 \times 10 ^ 4$ trajectories generated with common random numbers, and compare the cost differences between policies for each trajectory. 
When an exact solution cannot be obtained, we use the optimal value under full observation of the channel mode, referred to as the MDP relaxation, as a lower bound on the optimal value.

\subsection{Threshold Structure of Optimal Policy}
\begin{figure}[t]
 \centering
 \includegraphics[width=.98\linewidth]{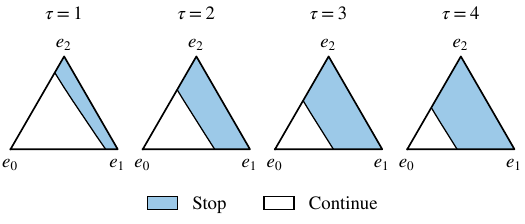}
 \caption{Stopping region of the exact solution on the belief simplex for each holding time $\tau$ in Setting~I with $M=2$.}
 \label{fig:stopping_region}
\end{figure}

Fig.~\ref{fig:stopping_region} illustrates the stopping regions of the exact solution for Setting~I with $M = 2$ on the belief simplex for each holding time. 
The stopping region includes the vertex $e_M$ of the worst mode for every positive value of $\tau$ shown and expands as $\tau$ increases.
This is consistent with Theorem~\ref{thm:threshold}~(b) and~(d).
Note that immediately after a successful transmission, namely $\tau = 0$, the stopping region is empty.

\subsection{Optimality and Computation Time}
\emph{Optimality:}
Table~\ref{tab:gap} shows the percentage cost difference from the exact solution for each policy.
For the learned policies, the average across $5$ seeds is shown, with the worst-case value indicated in parentheses.
The structured policies are within $0.05 \%$ for Setting~I with $M \leq 4$ and $0.03 \%$ for Setting~II with $M = 3,5,10$.
The number of parameters is only $8$, for example, when $M = 3$.
The MLP also demonstrates comparable performance, but a $16$-wide MLP diverged in one out of five seeds for Setting~I with $M = 4$.
While the threshold policy based solely on the holding time is within $0.2 \%$ of the exact solution under Setting~II, it is up to $1.13 \%$ worse under Setting~I, indicating that the benefit of using the belief is greater under Setting~I. 

The rollout policy incurs a cost $2$--$7\%$ higher than the optimal cost in both settings.
Nevertheless, it substantially improves upon the base policy, whose optimality gap is $36$--$68\%$ in Setting~I and $6$--$8\%$ in Setting~II.
The remaining gap may be attributed in part to the overestimation of the continuation cost.
Specifically, when the expected cost-to-go under the base policy exceeds $c_{\rm stop}$, the one-step lookahead assigns a higher cost to continuation than would be incurred by simply stopping at the next time step, thereby favoring premature stopping even after a single transmission failure.
Note that, due to computational constraints, the rollout policy was evaluated on a subset of $2000$ evaluation trajectories.
Moreover, $q$ was selected from $\{0,0.01,0.02,0.05,0.1,0.2,0.5,1\}$ using the same trajectories, which may bias the comparison in favor of the rollout policy.

\emph{Computation Time:}
Table~\ref{tab:gap} also reports the computation times.
The time required to compute the exact solution depends strongly on the setting.
In Setting~I, it increases by a factor of $30$ to $54$ with each unit increase in $M$, reaching $3.3$ hours at $M=4$.
In Setting~II, it grows more gradually, reaching $19$ minutes at $M=10$.
In contrast, the training time for the structured policy remains between $67$ and $83$ seconds across both settings and all values of $M$ considered.
The online computation time per decision exhibits little dependence on $M$, averaging approximately $2.4\,\mu\mathrm{s}$ for the structured policy, $35\,\mu\mathrm{s}$ for the exact policy, which requires evaluating the $\alpha$-vectors representing the value function, and $4$--$5\,\mathrm{ms}$ for the rollout policy.
Thus, although rollout requires no offline training, its online computation time per decision is more than three orders of magnitude greater than that of the structured policy.

\emph{Performance for $M=20$:}
In Setting~I with $M=20$, computing the exact solution is computationally prohibitive.
Nevertheless, the lower bound obtained via the MDP relaxation establishes that the optimality gap of the structured policy is at most $0.62\%$.
Furthermore, even the best of the three threshold policies based solely on $\tau$, $\beta(M)$, or the predicted transmission success probability incurs a cost $1.14\%$ higher than that of the structured policy.

\begin{table*}[t]
 \centering
  \caption{Computation time and cost gap from the exact solution. For the trained policies, the average over five seeds is shown with the worst value in parentheses. For $M=20$, the gap is measured from the lower bound given by the MDP relaxation, which provides an upper bound on the gap. Except for $M=20$, the half-width of the 95\% confidence interval of the gaps is at most $0.04\%$. Struct.: proposed structured policy; MLP-4 and MLP-16: MLPs with hidden widths 4 and 16; $\tau$-thr.: best threshold policy based only on $\tau$.}
 \label{tab:gap}
 \begin{tabular}{cc rr ccccc}
  \toprule
  & & \multicolumn{2}{c}{Time} & \multicolumn{5}{c}{Gap [\%]}\\
  \cmidrule(lr){3-4}\cmidrule(lr){5-9}
  Setting & $M$ & Exact & Struct. & Struct. & MLP-4 & MLP-16 & $\tau$-thr. & Rollout\\
  \midrule
  I  & 1  & 0.2\,s    & 80\,s & 0.00 (0.00) & 0.00 (0.00) & 0.00 (0.00) & 0.14 & 3.32\\
     & 2  & 7.3\,s    & 67\,s & 0.04 (0.05) & 0.02 (0.04) & 0.01 (0.02) & 1.13 & 6.73\\
     & 3  & 6.6\,min  & 80\,s & 0.02 (0.02) & 0.02 (0.02) & 0.00 (0.02) & 0.69 & 5.30\\
     & 4  & 3.3\,h    & 71\,s & 0.04 (0.04) & 0.04 (0.04) & 10.09 (50.39) & 0.68 & 5.88\\
     & 20 & N/A       & 68\,s & $\leq$0.62 ($\leq$0.62) & $\leq$0.61 ($\leq$0.62) & $\leq$0.60 ($\leq$0.63) & $\leq$1.77 & $\leq$5.93\\
  \midrule
  II & 3  & 6.9\,s    & 83\,s & 0.02 (0.03) & 0.02 (0.02) & 0.02 (0.02) & 0.09 & 3.23\\
     & 5  & 1.1\,min  & 76\,s & 0.02 (0.02) & 0.02 (0.03) & 0.02 (0.02) & 0.13 & 2.70\\
     & 10 & 18.9\,min & 73\,s & 0.02 (0.02) & 0.02 (0.02) & 0.01 (0.02) & 0.20 & 2.23\\
  \bottomrule
 \end{tabular}
\end{table*}

\subsection{Robustness of Training}

\emph{Sensitivity to the Step Size:}
Let $J_\tau$ denote the cost of the best $\tau$-threshold policy.
We classify a training run as a \emph{failure} if the cost $J$ of the learned policy exceeds $J_\tau$.
A failure is further classified as a \emph{collapse} if
\[
 J-J_\tau > \frac{c_{\rm stop}-J_\tau}{2}.
\]
This criterion is intended to capture severe performance degradation, such as convergence to a policy that stops immediately or never stops.
For all runs classified as failures, the difference between $J$ and $J_\tau$ was statistically significant.

\begin{figure}[t]
 \centering
 \includegraphics[width=\columnwidth]{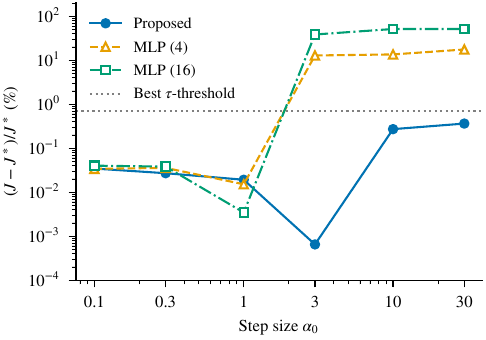}
 \caption{Cost gap from the optimal value versus the step size $\alpha_0$ in Setting~I with $M=3$. The markers indicate the average over five seeds, and the error bars indicate the range from the minimum to the maximum, extended to the lower limit of the vertical axis when the minimum is nonpositive. The dotted line indicates the best threshold policy based only on $\tau$.}
 \label{fig:robustness}
\end{figure}

Fig.~\ref{fig:robustness} shows the optimality gap as a function of the step-size parameter $\alpha_0$ in Setting~I with $M=3$.
For $\alpha_0\leq 1$, all methods achieve costs within $0.05\%$ of the optimal value.
At $\alpha_0=3$, however, three out of five runs for the width-$16$ MLP and one out of five runs for the width-$4$ MLP collapse to a policy that stops immediately.
In contrast, the proposed method exhibits no failures over the entire range of step sizes examined ($\alpha_0\leq 30$).

Similar trends are observed in the other configurations.
In Setting~I with $M=2$ and $5$, both MLPs exhibit collapse at $\alpha_0=3$, whereas the proposed method exhibits collapse only at $\alpha_0=10$.
Even at this step size, only one out of five runs collapses for the proposed method, compared with two to five runs for the MLPs.
Although a failure is also observed for the proposed method at $\alpha_0=3$ with $M=2$, the resulting cost is only slightly higher than $J_\tau$.
In Setting~II with $M=3$, the MLPs exhibit collapse for $\alpha_0\geq 30$, whereas the proposed method exhibits no failures up to $\alpha_0=100$.
These results suggest that the proposed method is less sensitive to the choice of step size and less prone to training collapse than the MLPs, although collapse may still occur for sufficiently large step sizes.

\emph{Monotonicity Violations:}
Unlike the proposed policy, the MLPs are not guaranteed to satisfy the monotonicity properties established in Theorem~\ref{thm:threshold}.
To quantify deviations from these properties, we examine pairs of beliefs $\beta_i \leq_{\rm r} \beta_j$ at the same holding time $\tau$ and record a violation whenever the learned policy stops at $\beta_i$ but continues at $\beta_j$.
In Setting~I with $M$ ranging from $2$ to $20$, the violation rate of the MLPs, averaged over random seeds, ranges from $0.1\%$ to $8\%$, reaching as high as $30\%$ for individual runs.
For the proposed policy, Proposition~\ref{prop:structured_class} guarantees a zero violation rate for any parameter vector.

\section{Conclusion}
\label{sec:conc}

This paper has investigated sensor scheduling for remote state estimation over a communication channel with a hidden Markovian mode.
By introducing state-space folding, we have restored the order-preserving properties of the transition kernels and established that the value function is increasing in the holding time and MLR increasing in the belief.
Furthermore, in the optimal stopping setting, we have shown that the stopping region is an MLR upper set that expands with the holding time and contains the worst-mode vertex whenever it is nonempty.
Consequently, the optimal policy admits a switching curve for each holding time, generalizing the scalar threshold structure in the binary case.
We have also constructed a low-dimensional policy class that preserves these structural properties and developed an algorithm for optimizing its parameters offline via SPSA.
Numerical examples have demonstrated that the proposed method achieves near-optimal performance with nearly constant training time over the range of channel dimensions examined.
The method is also applicable to problems for which computing the exact solution is computationally prohibitive.
Compared with unstructured policies, the proposed policies exhibit greater robustness to the choice of step size during training.
Furthermore, the proposed method outperforms the online rollout policy considered in this study while substantially reducing online computational cost.

Future work includes the development of policy design algorithms that more precisely reflect the structure of the optimal policy with theoretical performance guarantees, and game-theoretic analyses of security settings in which the channel mode is manipulated by an adversary.

%\appendices
\appendix
%\section{Proof of Proposition~\ref{prop:Bellman_equation}}
%\section{Proofs}

\subsection{Stochastic Orders and Total Positivity}
\label{app:SOT}
%We review the mathematical preliminaries required for the subsequent analysis.
We review stochastic orders and total positivity.
In what follows, every domain is assumed to be a subset of $\mathbb{Z}$ for notational simplicity, although the results are not restricted to the discrete case. 

We begin by defining FSD order and MLR order for probability distributions.
\begin{defin}
    Let $p_1(x)$ and $p_2(x)$ be probability mass functions defined on $\mcal{X}$.
    Then $p_2$ dominates $p_1$ in the FSD order (denoted by $p_1\leq_{\rm s} p_2$) if $\sum_{x\geq \ul{x}}p_1(x)\leq \sum_{x\geq \ul{x}}p_2(x)$ for any $\ul{x}$ and
    in the MLR order (denoted by $p_1\leq_{\rm r}p_2$) if
    %$p_1(x_1)p_2(x_2)-p_1(x_2)p_2(x_1)\geq 0$
    \[
     p_1(x_1)p_2(x_2)-p_1(x_2)p_2(x_1)\geq 0
    \]
    for any $x_1< x_2$.
\end{defin}
Note that for a binary set $\mcal{X}=\{0,1\}$ MLR dominance $p_1\leq_{\rm r}p_2$ is equivalent to $p_1(1)\leq p_2(1)$.

A function $f$ of probability mass functions is said to be MLR increasing if $p_1\leq_{\rm r}p_2$ implies $f(p_1)\leq f(p_2)$.
Similarly, a map $F$ whose values are probability mass functions is said to be MLR increasing if $p_1\leq_{\rm r}p_2$ implies $F(p_1)\leq_{\rm r}F(p_2)$.
%In particular, for $\mathcal{X}=\{0,1\}$, a function is MLR increasing if and only if it is increasing in $p(1)$.
MLR dominance implies FSD~\cite[Theorem 11.3]{krishnamurthy2025partially}.
%Moreover, MLR dominance implies ordering in expectation for all increasing functions~\cite[Theorem 10.4]{krishnamurthy2025partially}.
Moreover, FSD implies ordering in expectation for all increasing functions~\cite[Theorem 10.4]{krishnamurthy2025partially}.
\begin{lem}\label{lem:MLR_dom_FSD}
    %If the MLR dominance $p_1\leq_{\rm r}p_2$ holds, then
    %\[
    % \sum_{x}v(x)p_1(x)\leq\sum_{x}v(x)p_2(x)
    %\]
    %for any increasing function $v:\mcal{X}\to\mathbb{R}$.
    For any increasing function $v:\mcal{X}\to\mathbb{R}$,
    \[
    \textstyle{
     \sum_{x}v(x)p_1(x)\leq\sum_{x}v(x)p_2(x)
     }
    \]
    if and only if $p_1\leq_{\rm s}p_2$. 
    %If $p_1\leq_{\rm r}p_2$ then $\sum_{x}v(x)p_1(x)\leq\sum_{x}v(x)p_2(x)$ for any increasing function $v:\mcal{X}\to\mathbb{R}$.
\end{lem}
Subsequently, we define TP2 for nonnegative functions.
\begin{defin}
    %A stochastic kernel $M$ from $X$ to $Y$
    A nonnegative function $f(x,y)$
    is said to be totally positive of order two (TP2) if
    %$f(x_1,y_1)f(x_2,y_2)-f(x_1,y_2)f(x_2,y_1)\geq 0$
    \[
     f(x_1,y_1)f(x_2,y_2)-f(x_1,y_2)f(x_2,y_1)\geq 0
    \]
    for any $x_1< x_2$ and $y_1< y_2$.
\end{defin}
%(interpretation of TP2);
For a TP2 stochastic kernel, its induced transformation preserves the MLR order of the input distribution, and the converse also holds~\cite[Theorem 11.10]{krishnamurthy2025partially}.
\begin{lem}\label{lem:TP2_transformation}
    Let $P(y|x)$ be a stochastic kernel and define $q_i(y)\coloneqq \sum_{x\in\mcal{X}}P(y|x)p_i(x)$ for $i=1,2$.
    Then $q_1\leq_{\rm r}q_2$ for any $p_1\leq_{\rm r}p_2$ iff $P$ is TP2.
\end{lem}

TP2 is preserved under marginalization~\cite[Prop.~3.4]{karlin1980classes}.
\begin{lem}\label{lem:TP2_preservation}
    %Let $f_1(x,y)$ and $f_2(x,y)$ be TP2 functions.
    %Then their pointwise product $f_{\rm p}(x,y)\coloneqq f_1(x,y)f_2(x,y)$ is TP2.
    %Further, let $f_3(x,y)$ and $f_4(y,z)$ be TP2 functions. Then $f_{\rm m}(x,z)\coloneqq \sum_{y}f_3(x,y)f_4(y,z)$ is TP2.
    Let $f_1(x,y)$ and $f_2(x,y)$ be TP2 functions.
    Then $f(x,z)\coloneqq \sum_{y}f_1(x,y)f_2(y,z)$ is TP2.
\end{lem}

An important application of the TP2 property arises in Bayesian inference~\cite[Theorems 11.5,~11.11]{krishnamurthy2025partially}.
%The Bayes' rule preserves the order.
\begin{lem}\label{lem:Bayes_order_preservation}
    Define the posterior distribution
    %$p^+(x|y)\coloneqq K(y|x)p(x)/(\sum_{x' \in\mcal{X}}K(y|x')p(x'))$
    \[
     p^+(x|y)\coloneqq \dfrac{K(y|x)p(x)}{\sum_{x' \in\mcal{X}}K(y|x')p(x')}
    \]
    with a stochastic kernel $K(y|x)$.
    Then $p^+_1(\cdot|y)\leq_{\rm r} p^+_2(\cdot|y)$ for $p_1\leq_{\rm r} p_2$.
    Further, if $K(y|x)$ is TP2, then $p^+(\cdot|y_1)\leq_{\rm r} p^+(\cdot|y_2)$ for $y_1\leq y_2$.
\end{lem}
%(its interpretation);

%Another related application is the Topkis' monotonicity theorem~\cite[Theorem 10.2]{krishnamurthy2025partially} under submodularity.

\subsection{Proof of Proposition~\ref{prop:Bellman_equation}}
\label{app:convergence}
We follow the weighted sup-norm approach described in~\cite[Sec.~1.5]{bertsekas2012dynamicII}.
The key step in our setting is to construct a weight function $s(\tau)$ such that the one-stage cost has a finite weighted sup-norm and the Bellman operator becomes a contraction.
%We prove Prop.~\ref{prop:Bellman_equation} beginning with the following lemma.
We begin with the following lemma.
\begin{lem}\label{lem:Anorm_eval}
    For any $r > \rho(A)^2$, there exists $C > 0$ such that $\|A^\tau\|_2^2 \leq C r^\tau$ for any $\tau \in \mcal{T}$.
\end{lem}
\begin{proof}
    First, from Gelfand's formula~\cite{kozyakin2009accuracy}, we have $\lim_{\tau \to \infty} \|A^\tau\|_2^{2/\tau} = \rho(A)^2 <r$.
    Thus, there exists $\bar{\tau} \in \mcal{T}$ such that $\|A^\tau\|_2^2 \leq r^\tau$ for any $\tau > \bar{\tau}$.
    Hence, choosing
    \[
    \textstyle{
    C := \max\left\{
    1, \max_{0 \leq \tau \leq \bar{\tau}}
    \|A^\tau\|_2^2/r^\tau
    \right\}
    }
    \]
    leads to the claim.
\end{proof}

Under Assumption~\ref{assum:success_trans_prob}, we can choose $r$ such that
\[
\max\{1,\rho(A)^2\}<r<1/(1-\underline{\lambda}).
\]
Furthermore, since $\gamma \in (0,1)$, we can choose
$K > 0$ sufficiently large such that
$\alpha := \gamma\left(1+1/(K+1)\right)<1.$
%\[
%\alpha := \gamma\left(1+1/(K+1)\right)<1.
%\]
Define the weight function $s:\mcal{T}\to\mathbb{R}$ by $s(\tau):=K+r^\tau.$
For a function $f:\mcal{T}\times\Delta(\iTheta)\times\mcal{A}\to\mathbb{R}$, define the weighted sup-norm by
$\|f\|_s:=\sup_{\tau,\beta,a}|f(\tau,\beta,a)|/s(\tau).$
%\[
%\textstyle{
%\|f\|_s:=\sup_{\tau,\beta,a}
%|f(\tau,\beta,a)|/s(\tau).
%}
%\]
Let $\mcal{B}$ denote the space of all such functions with finite weighted sup-norm.
%Note that $(\mcal{B},\|\cdot\|_s)$ is a Banach space.
The following lemma holds.
\begin{lem}\label{lem:c_prop}
The following properties hold:
(a) $c \in \mcal{B}$,
(b) For any $(\tau,\beta,a)$,
$\gamma\sum_{y\in\mcal{Y}}
\sigma(\tau,\beta,y,a)s(y)
\leq \alpha s(\tau).$
%\[
%\gamma\sum_{y\in\mcal{Y}}
%\sigma(\tau,\beta,y,a)s(y)
%\leq \alpha s(\tau).
%\]
\end{lem}
\begin{proof}
For (a), note that $\tr{MXM^\top} \leq \|M\|_2^2\tr{X}$
for any $X\succeq 0$.
Thus, by Lemma~\ref{lem:Anorm_eval}, we have
\[
\begin{taligned}
c_s(\tau)
&=\tr{A^\tau\bar{P}(A^\tau)^\top}+\sum_{t=0}^{\tau-1}\tr{A^tQ(A^t)^\top}\\
&\leq Cr^\tau\tr{\bar{P}}+C\sum_{t=0}^{\tau-1}r^t\tr{Q}\\
&\leq C\left(\tr{\bar{P}}+\frac{\tr{Q}}{r-1}\right)r^\tau,
\end{taligned}
\]
where the last inequality follows from $r>1$.
Since $c_a(a)$ is bounded and $s(\tau)\geq r^\tau\geq 1$,
property (a) follows.

For (b), let $\sigma_y:=\sigma(\tau,\beta,y,a)$
for notational simplicity.
Since $\sigma_0\geq\underline{\lambda}$, we have
\[
\begin{taligned}
\sum_{y\in\mcal{Y}}\sigma_y s(y)
&=\sigma_0 s(0)+(1-\sigma_0)s(\tau+1)\\
&=K+\sigma_0+(1-\sigma_0)r^{\tau+1}\\
&\leq K+1+(1-\underline{\lambda})r^{\tau+1}\\
&\leq K+1+r^\tau=s(\tau)+1,
\end{taligned}
\]
where the last inequality follows from
$(1-\underline{\lambda})r<1$.
Therefore, since $s(\tau)\geq K+1$, we obtain
$\gamma\sum_{y\in\mcal{Y}}\sigma_y s(y)\leq\gamma\left(1+\frac{1}{K+1}\right)s(\tau)=\alpha s(\tau),$
%\[
%\begin{taligned}
%\gamma\sum_{y\in\mcal{Y}}\sigma_y s(y)
%&\leq\gamma\left(1+\frac{1}{K+1}\right)s(\tau)\\
%&=\alpha s(\tau),
%\end{taligned}
%\]
which proves property (b).
\end{proof}

Finally, we show Prop.~\ref{prop:Bellman_equation} using the contraction property implied by Lemma~\ref{lem:c_prop}.

\begin{proof}
Let $Q,Q'\in\mcal{B}$.
For notational simplicity, let $Z_t:=(\tau_t,\beta_t)$ and denote by $\mathbb{E}_{z,a}$ the expectation conditional on $Z_0=z=(\tau,\beta)$ and $a_0=a$.
By Lemma~\ref{lem:c_prop}(b), we have
\[
\begin{taligned}
&|(\mathfrak{T}Q)(z,a)-(\mathfrak{T}Q')(z,a)|\\
&\leq\gamma\mathbb{E}_{z,a}
\left[\max_{a'\in\mcal{A}}
|(Q-Q')(Z_1,a')|\right]\\
&\leq\gamma\mathbb{E}_{z,a}[s(\tau_1)]
\|Q-Q'\|_s\leq\alpha s(\tau)\|Q-Q'\|_s.
\end{taligned}
\]
Thus,
$\|\mathfrak{T}Q-\mathfrak{T}Q'\|_s\leq\alpha\|Q-Q'\|_s.$
%\[
%\|\mathfrak{T}Q-\mathfrak{T}Q'\|_s\leq\alpha\|Q-Q'\|_s.
%\]
%Furthermore, since $\mathfrak{T}0=c\in\mcal{B}$ by Lemma~11(a), $\mathfrak{T}$ maps $\mcal{B}$ into itself.
Hence, $\mathfrak{T}$ is a contraction mapping on $\mcal{B}$.
By the Banach fixed-point theorem~\cite[Prop.~1.5.1]{bertsekas2012dynamicII}, there exists a unique fixed point $Q^*\in\mcal{B}$, and $\mathfrak{T}^n Q_0$ converges to $Q^*$ in the weighted sup-norm for any $Q_0\in\mcal{B}$.
%Thus, Prop.~\ref{prop:Bellman_equation} holds.
Thus, the claim holds.
\end{proof}

\subsection{Proof of Lemma~\ref{lem:folded_TP2}}
\label{app:folded_TP2}
\begin{proof}
For $(\delta, \tau)$ in $\Pfh$, consider the cross-difference
$\Delta_{\tau, \delta}\coloneqq\Pfh(0 | \tau_1, \theta, a)\Pfh(1 | \tau_2, \theta, a) - \Pfh(1 | \tau_1, \theta, a)\Pfh(0|\tau_2, \theta, a)$ for $\tau_1 \leq \tau_2$.
It can be confirmed that $\Delta_{\tau, \delta}=0$
because $\Pfh$ is independent of $\tau$.
For $(\delta, \theta)$, consider
$\Delta_{\theta, \delta} \coloneqq \Pfh(0 | \tau, \theta_1, a) \Pfh(1 | \tau, \theta_2, a) - \Pfh(1 | \tau, \theta_1, a) \Pfh(0 | \tau, \theta_2, a)$
and then
\[
\begin{array}{ll}
\Delta_{\theta, \delta} & \hs = \lambda(\theta_1, a)(1 - \lambda(\theta_2, a)) - (1 - \lambda(\theta_1, a)) \lambda(\theta_2, a) \\
 & \hs = \lambda(\theta_1, a) - \lambda(\theta_2, a)
\end{array}
\]
for $\theta_1 < \theta_2$, which is nonnegative from~\eqref{eq:lambda_monotone}.
It is clear from the definition that $\Bf$ is TP2 in the $(\zeta, \delta)$ direction.
Since $\Kf$ is defined by marginalization with respect to $\delta$, the TP2 property in the $(\tau, \zeta)$ direction follows from Lemma~\ref{lem:TP2_preservation}. 
Finally, since $\Bf(\zeta|\delta,\theta)$ is independent of $\theta$ and $\Kf$ is defined by marginalization with respect to $\delta$, $\Kf$ is TP2 in the $(\theta, \zeta)$ direction.
\end{proof}

\subsection{Proof of Lemma~\ref{lem:line_order}}
\label{app:line_order}
\begin{proof}
Throughout this proof, we assume that $\theta_1 < \theta_2$.
    (a) Since $e_M(\theta_1) = 0$, the cross-difference $\beta(\theta_1)e_M(\theta_2) - \beta(\theta_2)e_M(\theta_1)$ is nonnegative. It also follows that $e_0 \leq_{\rm r} \beta$ by the same reasoning from $e_0(\theta_2) = 0$.
    (b) When $i < j$, the negative term $e_i(\theta_2) e_j(\theta_1)$ is nonzero only if $\theta_2 = i$ and $\theta_1 = j$. However, this contradicts $\theta_1 < \theta_2$ and $i < j$.
    (c) When $\theta_2 < M$, the cross-difference is $(1 - \epsilon_1)(1 - \epsilon_2)\{\bar{\beta}(\theta_1)\bar{\beta}(\theta_2) - \bar{\beta}(\theta_2)\bar{\beta}(\theta_1)\} = 0$. When $\theta_2 = M$, since $\bar{\beta}(M) = 0$, the cross-difference is $\{(1 - \epsilon_1)\epsilon_2 - \epsilon_1(1 - \epsilon_2)\}\bar{\beta}(\theta_1) = (\epsilon_2 - \epsilon_1)\bar{\beta}(\theta_1) \geq 0$. The same holds for $e_0$.
    (d) This follows immediately from the definition.
\end{proof}

\subsection{Proof of Theorem~\ref{thm:threshold}}
\label{app:threshold}
\begin{proof}
    Since $c_{\rm stop}$ is a constant, Theorem~\ref{thm:monotonicity} implies that $\Delta Q(\tau,\beta) \coloneqq Q(\tau, \beta, 1) - Q(\tau, \beta, 0) = c_{\rm stop} - Q(\tau, \beta, 0)$ is decreasing in $\tau$ and MLR decreasing in $\beta$.
    Since ties are resolved in favor of stopping, $\mcal{R}_1(\tau) = \{\beta: \Delta Q(\tau, \beta) \leq 0\}$.
    If $\beta_1 \in \mcal{R}_1(\tau)$ and $\beta_1 \leq_{\rm r} \beta_2$, then $\Delta Q(\tau, \beta_2) \leq \Delta Q(\tau, \beta_1) \leq 0$, i.e., $\beta_2 \in \mcal{R}_1(\tau)$.
    Hence $\mcal{R}_1(\tau)$ is an upper set and $\mcal{R}_2(\tau)$ is a lower set with respect to $\leq_{\rm r}$.
    (a) From Lemma~\ref{lem:line_order}~(c), an increase in $\epsilon$ corresponds to an increase in the MLR order on $L(e_M,\bar{\beta})$ and to a decrease on $L(e_0,\bar{\beta}')$.
    Hence the claim follows from the upper set property.
    (b) From Lemma~\ref{lem:line_order}~(a), $e_M \in \mcal{R}_1(\tau)$ if $\mcal{R}_1(\tau) \neq \emptyset$.
    For $\beta \in \mcal{R}_1(\tau) \setminus \{e_M\}$, the segment from $\beta$ to $e_M$ given by Lemma~\ref{lem:line_order}~(d) is contained in $\mcal{R}_1(\tau)$ from (a).
    Therefore, every point in $\mcal{R}_1(\tau)$ is connected to $e_M$ by a segment within $\mcal{R}_1(\tau)$.
    The claim for $\mcal{R}_2(\tau)$ follows in the same manner with the segments $L(e_0, \bar{\beta}')$.
    The claim on $\epsilon_{\rm th}$ follows from (a).
    (c) Since the vertices are arranged in a total order by Lemma~\ref{lem:line_order}~(b), the vertices belonging to the upper set $\mcal{R}_1(\tau)$ form the tail $\{e_{i^\ast(\tau) + 1}, \ldots, e_M\}$ of this order. Since (b) implies that $e_M \in \mcal{R}_1(\tau)$ and $e_0 \in \mcal{R}_2(\tau)$, it follows that $i^\ast(\tau) \in \{0, \ldots, M-1\}$.
    (d) If $\beta \in \mcal{R}_1(\tau_1)$, then by $\Delta Q(\tau_2, \beta) \leq \Delta Q(\tau_1, \beta) \leq 0$, it follows that $\beta \in \mcal{R}_1(\tau_2)$.
\end{proof}

\section*{Acknowledgment}
The authors used GPT-6.3 Astra to improve the clarity and grammar of the manuscript and check the consistency of the mathematical exposition.
All suggestions were independently reviewed and verified by the authors.

\bibliographystyle{IEEEtran}
\bibliography{TCNS2026refs}

\end{document}